\documentclass[twocolumn]{svjour3}
\smartqed

\PassOptionsToPackage{table}{xcolor}
\usepackage{tikz}
\usetikzlibrary{shapes}
\usepackage{graphicx}
\usepackage{subfigure}
\usepackage{lmodern}
\usepackage{booktabs}
\usepackage{algorithm,algpseudocode}
\usepackage{float}
\usepackage{amssymb}
\usepackage{amsmath}
\usepackage{bm}
\usepackage{hyperref}
\usepackage{natbib}
\usepackage[switch]{lineno}
\usepackage{soul}
\usepackage{placeins}

\usepackage{tabularx}
\usepackage{microtype}
\usepackage[T1]{fontenc}            
\usepackage[range-phrase = --,range-units = single, product-units = power, per-mode = symbol]{siunitx}
\DeclareSIUnit\pixel{px}
\DeclareSIUnit\rpm{RPM}

\usepackage{multirow}

\usepackage{comment}

\newlength{\tabind}
\newcommand*{\T}{\mathsf{T}}

\allowdisplaybreaks

\newlength{\figsingle}
\newlength{\figdouble}
\AtBeginDocument{%
	\setlength{\figsingle}{\ifdim 84mm>\columnwidth \columnwidth\else 84mm\fi}%
	\setlength{\figdouble}{\ifdim 174mm>\textwidth \textwidth\else 174mm\fi}%
}

\begin{document}

\title{On the vortex shedding from a propeller at low Reynolds numbers in transient conditions}

\author{
	Manuel Ratz \and
	Andrea Sciacchitano \and
	Miguel A. Mendez
}
\institute{
	Manuel Ratz \at
	Environmental and Applied Fluid Dynamics, von Karman Institute for Fluid Dynamics, Sint-Genesius-Rode, Belgium \\
	Aero-Thermo-Mechanics Laboratory, École Polytechnique de Bruxelles, Université Libre de Bruxelles, Brussels, Belgium \\
	\email{manuel.ratz@vki.ac.be}
	\and
	Andrea Sciacchitano \at
	Faculty of Aerospace Engineering, Delft University of Technology, Delft, The Netherlands \\
	\email{a.sciacchitano@tudelft.nl}
	\and
	Miguel A. Mendez \at
	Department of Control Engineering and System Analysis, École Polytechnique de Bruxelles, Université Libre de Bruxelles, Brussels, Belgium \\
	Environmental and Applied Fluid Dynamics, von Karman Institute for Fluid Dynamics, Sint-Genesius-Rode, Belgium \\
	Experimental Aerodynamics and Propulsion Lab, Universidad Carlos III de Madrid, Leganés, Spain \\
	\email{miguel.alfonso.mendez@vki.ac.be}
}

\date{\today}

\maketitle

\begin{abstract}
Small propellers on multirotor unmanned aerial vehicles operate at Reynolds numbers where changes in boundary-layer development can substantially affect the blade wake and generated thrust. The transient evolution of the flow around the blades and its implications for aerodynamic loads remain poorly understood. This study investigates a two-bladed propeller in axial inflow subjected to open-loop rotational-speed steps between 3000 and \SI{5000}{\rpm}. Two pitch offsets, $\Theta = 5$ and $\SI{10}{\degree}$, and chord-based Reynolds numbers from \num{50100} to \num{81800} were considered. Thrust measurements were combined with phase-locked planar particle tracking velocimetry at \SI{60}{\percent} radius. Scattered tracking data were analyzed using radial basis functions; transient and steady wakes were compared using the mean flow, proper orthogonal decomposition, and a cosine similarity of the spatial covariance. In steady conditions, the wake shifts from bluff-body-like vortex shedding at minimum speed to smaller-scale shedding at maximum speed. During the transients, thrust departs from its steady value by up to \SI{-17}{\percent} during acceleration and \SI{8}{\percent} during deceleration, opposite to the trend expected from dynamic rotor inflow. At the lower pitch, the wake during strong acceleration most closely resembles the steady wake at a speed 250 to \SI{500}{\rpm} higher. At the higher pitch, no such shift is detected, despite thrust deviations of $-9$ and \SI{5}{\percent}.
\end{abstract}

\vspace{-5mm}

\section{Introduction}
\label{sec:1}

Over the past decade, interest in multirotor unmanned aerial vehicles (UAVs) has grown steadily, with applications ranging from search-and-rescue missions to environmental protection \citep{Hassanalian2017,Ayamga2021}. Their propellers operate at low chord-based Reynolds numbers ($\mathcal{O}(10^4$--$10^5)$), where the boundary layer over a blade can separate, transition to turbulence, and reattach, forming a laminar separation bubble (LSB) \citep{Carmichael1981,Lissaman1983,Mueller2003} over the suction side. Experiments have extensively characterized LSBs \citep[e.g.,][]{Burgmann2008,Boutilier2012}, and their topology was found to depend strongly on the angle of attack \citep{Yang2008}, Reynolds number \citep{Boutilier2012,Winslow2018}, and free-stream turbulence \citep{Wang2014,Yu2024b}. At sufficiently low angles of attack, the boundary layer can separate near mid-chord and reattach or remain separated, depending on the Reynolds number. This changes both the flow over the airfoil and its vortex-shedding behavior \citep{Bastedo1986,Yarusevych2006,Park2020a}.

Multirotor UAVs primarily regulate thrust by varying rotational speed. In axial flow, changing rotational speed also changes the advance ratio and, consequently, the effective angle of attack \citep{Leishman2016}. Under steady conditions, laminar separation, both with and without reattachment, has been documented at different advance ratios \citep{Grande2021,Grande2022}. The boundary layer may therefore switch between these states during a rotor transient. An accelerating rotor also experiences a lag in the induced velocity compared to the blade velocity, leading to dynamic inflow effects  \citep{Pitt1981, Peters1991, Peters1995}. As a result, the effective angle of attack, and hence the thrust, is higher (lower) during acceleration (deceleration) than under steady conditions. However, these models do not account for the blade boundary layer or for delayed separation and reattachment.

Transient changes in separating and reattaching boundary layers have received less attention in rotor studies. For unsteady free-stream changes, acceleration (deceleration) moved the laminar separation downstream (upstream) \citep{Ellsworth1991,Greenblatt2023,Strangfeld2025,Jardin2026}, due to the favorable temporal pressure gradient. For quasi-steady free-stream changes on airfoils and finite wings \citep{LeFouest2021,Toppings2023,Toppings2024,Toppings2025}, stall onset and the formation and bursting of the LSB were delayed relative to steady conditions. Lift hysteresis was also smaller for a finite wing than for an airfoil \citep{Toppings2024,Toppings2025}. These findings do not transfer directly to propellers: rotation delays stall \citep{Himmelskamp1945}, and numerical simulations of rotating wind-turbine blades have shown that rotation modifies the LSB \citep{Fava2024b,Khedr2025}. Accordingly, dynamic stall of helicopter blades is also studied on full rotors \citep[e.g.,][]{Mulleners2012b,Schwermer2019}.

Studies of LSBs on full rotors have focused mainly on steady conditions, using particle image velocimetry \citep[PIV,][]{Raffel2018} and oil-flow visualization \citep{Grande2021,Grande2022}, temperature-sensitive paint \citep{Li2024b}, and infrared thermography \citep{Jaroslawski2022}. However, PIV struggles to resolve thin LSBs \citep{Grande2021} due to the limited near-wall resolution, while temperature-sensitive paint and oil-flow visualization respond too slowly to resolve rotor transients. In transient infrared thermography experiments with cyclic pitch, aerodynamic hysteresis could not be clearly distinguished from measurement-induced hysteresis \citep{Weiss2020}, limiting transient measurements of boundary layers on rotors. Experiments involving transient Reynolds-number changes instead mainly focused on loads in forward flight \citep{Sekula2022} and loads and wake flow fields in hover \citep{Chance2026}. In other studies, the blade flow remained attached and quasi-steady across advance ratios \citep{Ratz2026b}, or an LSB remained reattached or burst throughout the transient in hover \citep{Ratz2026d}. Changes to the LSB topology and vortex shedding due to Reynolds number changes remain unexplored. Pitch angle changes on rotors have also been studied \citep[e.g.,][]{Carpenter1953,Duraisamy2008,Woodgate2021}, but mostly on helicopter rotors operating at much higher Reynolds numbers. The combined effects of changing Reynolds number and angle of attack, along with changes in boundary-layer state, and their impact on thrust remain unexplored for propellers.
	
This work characterizes propeller blades at two fixed additional pitch offsets, $\Theta =5$ and $\SI{10}{\degree}$, in axial inflow during open-loop rotational-speed steps between 3000 and \SI{5000}{\rpm}, corresponding to chord-based Reynolds numbers from \num{50100} to \num{81800}. The free-stream velocities were selected so that, at \SI{60}{\percent} radius, the wake shifts from large- to small-scale vortex shedding between the minimum and maximum rotational speeds. Thrust was measured using a load cell, and the flow fields at \SI{60}{\percent} radius were characterized with particle tracking velocimetry \citep[PTV,][]{Dabiri2019}, which provides higher spatial resolution than PIV \citep{Kaehler2012a,Kaehler2012b,Kaehler2016}. Transient effects were quantified by comparing the wake measurements during speed changes with steady reference measurements. The scattered tracking data were analyzed using radial basis functions \citep[RBFs,][]{Zhang2000,Fornberg2015}, with ensemble regression \citep{Ratz2024} and a data-tailored basis \citep{Rigutto2026}. Because the near-surface resolution was insufficient to identify transient LSB dynamics directly, the boundary-layer state was inferred from wake vortex shedding. Proper orthogonal decomposition \citep[POD,][]{Lumley1981,Berkooz1993} was used to characterize this shedding. A second RBF regression of the wake snapshots enabled a meshless POD \citep{Tirelli2025a} based on analytical inner products \citep{Ratz2026a}. The steady and transient PODs were compared using a cosine similarity of the covariance matrices \citep{Escoufier1973,Robert1976} to quantify departures from steady conditions during acceleration and deceleration.

The remainder of the manuscript is organized as follows. Section~\ref{sec:2} describes the test rig and PTV setup, and Sec.~\ref{sec:3} presents the PTV and RBF data-processing methods. Section~\ref{sec:4} first examines thrust deviations from the steady trend, then establishes the flow states at constant rotational speed, and finally compares the steady and transient wakes. Section~\ref{sec:5} summarizes the findings and outlines future work.

\begin{figure}
	\centering
	\includegraphics[width=\figsingle,clip,trim=0cm 7.5cm 16.93333cm 0cm]{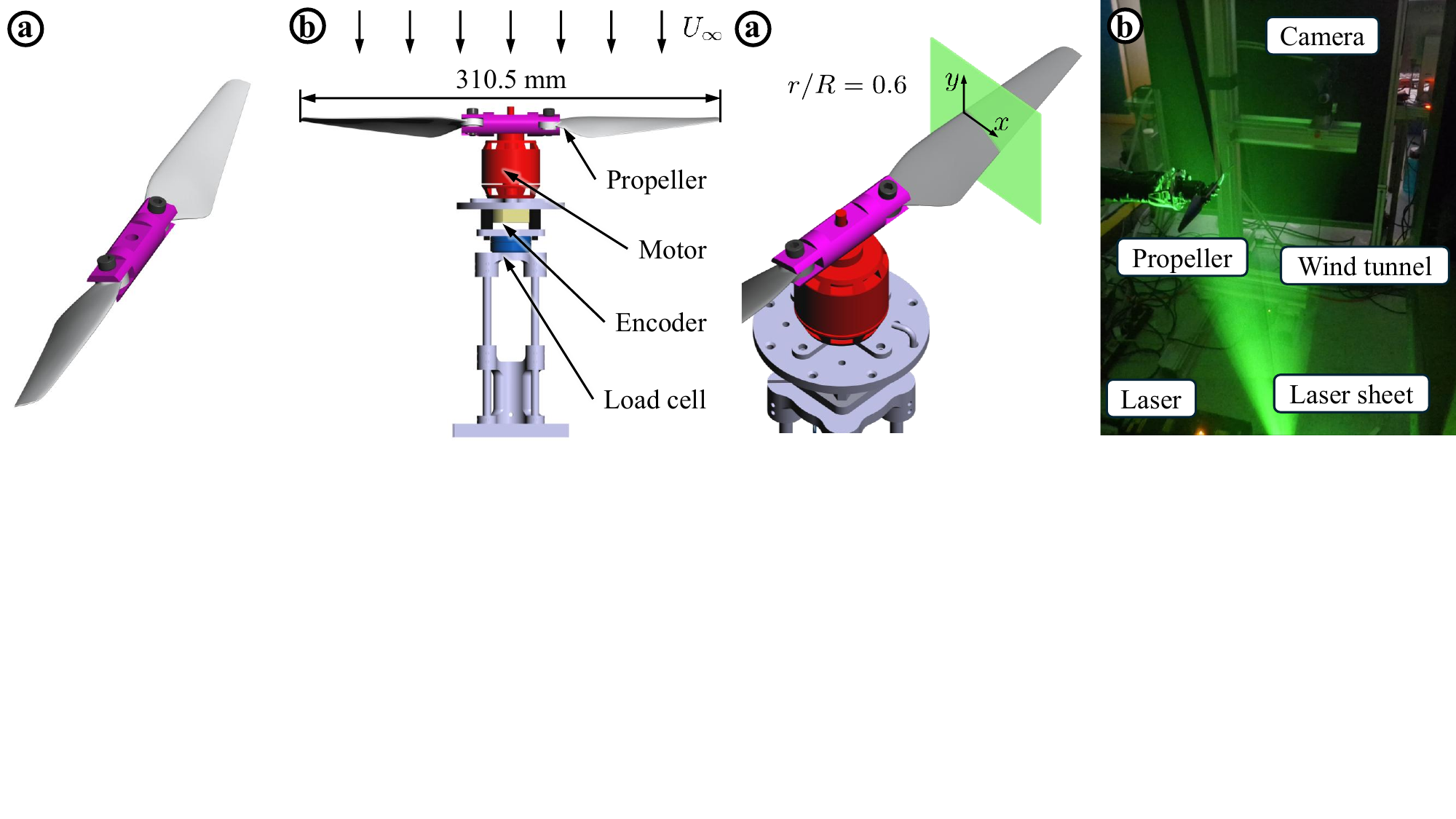}
	\caption{Propeller test rig. Custom propeller consisting of the blades (grey) bolted to the blade holder for $\Theta = \SI{10}{\degree}$ (pink) (\textbf{a}). Propeller test rig with the motor (red), encoder (yellow), and load cell (blue) together with the wind tunnel velocity $U_\infty$ (\textbf{b})}
	\label{fig:setup_sketch}
\end{figure}

\section{Experimental setup}
\label{sec:2}

Measurements were conducted in the W-tunnel at TU Delft, a low-speed, open-jet wind tunnel with a square exit nozzle measuring \qtyproduct{60 x 60}{\centi\meter}. The tunnel has an area contraction ratio of 4:1 and a turbulence intensity of approximately \SI{0.5}{\percent} across the tested velocity range. A two-bladed propeller was positioned approximately one diameter downstream of the nozzle exit, with the wind-tunnel velocity $U_\infty$ normal to the propeller disk. The propeller was tested at constant rotational speed under steady conditions and with open-loop control-signal steps under transient conditions.

The propeller consisted of a CNC-machined blade holder fitted with Holybro X500 V2 1045 blades. Two holders were used, adding pitch offsets of $\Theta=5$ and \SI{10}{\degree} to the inherent pitch of the blades. The resulting propeller diameter was $D = \SI{310.5}{\milli\meter}$. Figure~\ref{fig:setup_sketch}(a) shows the \SI{10}{\degree} holder and propeller blades; Fig.~\ref{fig:setup_sketch}(b) shows the drivetrain and the oncoming flow. The propeller was mounted on a T-Motor AT3520 550KV brushless DC motor, driven by a T-Motor AT75A 2--6S electronic speed controller (ESC). A Raspberry Pi 5 controlled the ESC and sampled the thrust signal from a FUTEK QMA150 load cell via an MCC 128 DAQ HAT. Rotational speed was measured using a CUI AMT11 incremental encoder with 2048 pulses per revolution. An Arduino GIGA R1 WiFi counted the pulses and transmitted the measurements to the Raspberry Pi. Further details of the blade geometry and drivetrain are provided in \cite{Ratz2026d}.

\begin{figure}
	\centering
	\includegraphics[width=\figsingle,clip,trim=16.93333cm 7.5cm 0cm 0cm]{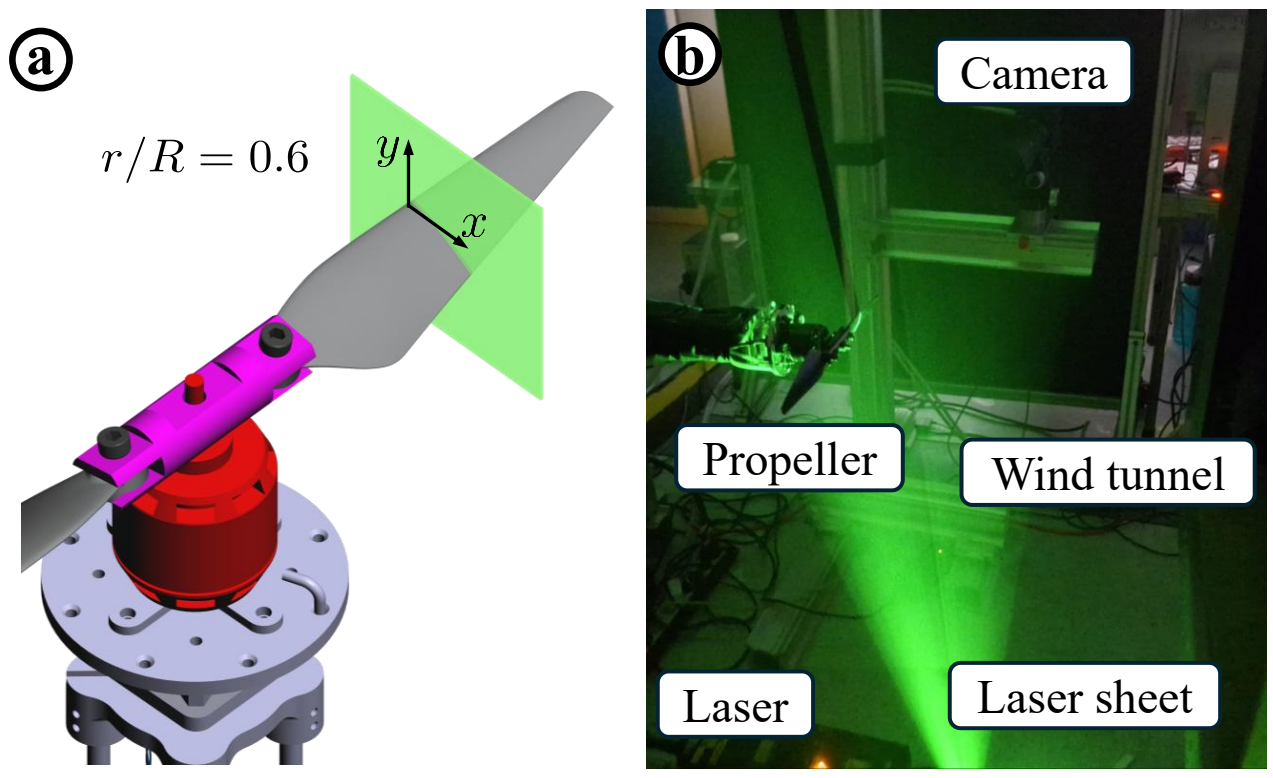}
	\caption{PIV/PTV measurement setup. Laser sheet location at \SI{60}{\percent} radius with the coordinate system $(x, y)$ used throughout the remainder of the manuscript (\textbf{a}) and propeller mounted in the wind tunnel with the most important components of the acquisition system (\textbf{b})}
	\label{fig:piv_setup}
\end{figure}
	
\begin{table}[hbt!]
	\caption{\label{tab:piv_params} Parameters of the PIV/PTV system}
	\centering
	\begin{tabular}{lc}
		\hline
		\hline\\[-7pt]
		Camera & LaVision Imager sCMOS \\
		Pixel size $[\si{\micro\meter^2}]$ & \numproduct{6.5 x 6.5} \\
		Sensor size $[\si{\pixel^2}]$ & \numproduct{2560 x 2160} \\
		Field of view $[\si{\milli\meter^2}]$ & \numproduct{51.8 x 43.7} \\
		Focal length $[\si{\milli\meter}]$ & AF Micro-Nikkor 200 \\
		Aperture $f\#$ & $11$ \\ 
		Magnification & 0.321 \\
		Digital resolution $[\si{\pixel\per\milli\meter}]$ & 49.4  \\
		Pulse separation $[\si{\micro\second}]$ & \\
		\hspace{0.1cm}Steady & \numrange{8}{15}\\
		\hspace{0.1cm}Transient & 8 \\
		Laser sheet thickness $[\si{\milli\meter}]$ & 1.5 \\
		Acquisition software & DaVis 8.4 \\
		Particle seeding diameter $[\si{\micro\meter}]$ & 1 \\
		& \\[-7pt]
		\hline
		\hline
	\end{tabular}
\end{table}
	
\subsection{Particle image/tracking velocimetry setup}
\label{sec:2_1}

The flow field was measured using a planar, two-pulse PIV system, with PTV analysis using PIV as a predictor. System parameters are listed in Table~\ref{tab:piv_params}. Measurements were acquired at $r/R=\SI{60}{\percent}$, where $R$ is the propeller radius and $r$ the radial coordinate, shown in Fig.~\ref{fig:piv_setup}(a). The test room was seeded with a water-glycol mixture (SAFEX-Inside-Nebelfluid) generated by a SAFEX Twin Fog unit, yielding a median particle diameter of \SI{1}{\micro\meter}. Quantel Evergreen EVG00200 Nd:YAG laser with a maximum frequency of \SI{15}{\hertz} was used to form a laser sheet using a cylindrical and spherical lens. Figure~\ref{fig:piv_setup}(b) shows the facility during acquisition. To reduce reflections, the propeller blades, blade holder, and motor were coated with multiple thin layers of matte black paint to produce a smooth finish.

\begin{table}[t]
	\caption{\label{tab:exp_params} Experimental test matrix}
	\centering
	\begin{tabular}{lcc}
		\hline
		\hline\\[-0.25cm]
		$\Theta$ $[\si{\degree}]$ & 5 & 10 \\[0.1cm]
		\hline\\[-0.25cm]
		$c$ $[\si{\milli\meter}]$ & \multicolumn{2}{c}{24.6}\\
		$U_\infty$ $[\si{\meter\per\second}]$ & 9 & 11 \\
		$J$ & \numrange{0.35}{0.58} & \numrange{0.43}{0.71} \\
		$r/R$ & 0.6 & 0.6 \\
		$\langle \tau \rangle_{\mathrm{10-90}}$ & 153 & 151 \\
		$\langle \tau \rangle_{\mathrm{90-10}}$ & 218 & 180 \\
		$\text{Re}_{c}$ $[10^4]$ & \numrange{5.01}{8.11} & \numrange{5.11}{8.18} \\
		$\vert c \hspace{0.03cm} \langle a \rangle_\mathrm{blade} / \langle u \rangle_\mathrm{blade}^2 \vert$ & & \\
		\hspace{0.1cm} Step up & $\leq 0.005$ & $\leq 0.005$ \\
		\hspace{0.1cm} Step down & $\leq 0.003$ & $\leq 0.004$ \\[0.1cm]
		\hline
		\hline
	\end{tabular}
\end{table}

Droplets were imaged using a LaVision Imager \mbox{sCMOS} camera with a resolution of $\SI{2560}{\pixel} \times \SI{2160}{\pixel}$ and a pixel pitch of \SI{6.5}{\micro\meter}. An AF Micro-Nikkor \SI{200}{\milli\meter} lens was set to an aperture of $f\#=11$ to keep particles across the measurement plane in focus. This configuration provided a digital resolution of \SI{49.4}{\pixel\per\milli\meter} and a field of view of \qtyproduct{51.8 x 43.7}{\milli\meter} in the $x$ and $y$ directions (axes defined in Fig.~\ref{fig:piv_setup}(a)). Because a winglet at the propeller tip obstructed the direct view, the camera was mounted using a Scheimpflug adapter at an angle of less than \SI{5}{\degree} to the laser plane. No geometric correction was applied: the estimated bias error was below \SI{0.4}{\percent} and affected both steady and transient measurements.

\subsection{Test procedure and test matrix}
\label{sec:2_2}

The two blade holders were tested at different free-stream velocities: $U_\infty = \SI{9}{\meter\per\second}$ for $\Theta=\SI{5}{\degree}$ and $U_\infty = \SI{11}{\meter\per\second}$ for $\Theta = \SI{10}{\degree}$. Preliminary experiments were used to select velocities at which the wake topology at $r/R=0.6$ changes between $n=3000$ and \SI{5000}{\rpm}, as discussed in Sec.~\ref{sec:4_2}.

Under steady conditions, measurements were acquired at rotational speeds from $n = 2750$ to \SI{5250}{\rpm} in steps of \SI{250}{\rpm}, held constant using a PID controller. Rotational speed and thrust were recorded at \SI{500}{\hertz} and \SI{10}{\kilo\hertz}, respectively, for \SI{30}{\second}. At each speed, $500$ phase-locked PIV image pairs were recorded. The encoder index pulse determined the blade position and triggered image acquisition.

In transient conditions, the propeller was subjected to open-loop steps of the control signal, corresponding to changes between 3000 and \SI{5000}{\rpm}. Acceleration (step up) and deceleration (step down) were measured within the same test cycle, i.e., every step up was followed by a step down. Thrust and rotational speed data were acquired at \SI{10}{\kilo\hertz} and \SI{500}{\hertz}, respectively, for \SI{0.3}{\second} (\SI{0.4}{\second}) after the step up (down), with \SI{0.1}{\second} of closed-loop correction between the steps, and the sequence was repeated 500 times for ensemble averaging during post-processing (see Sec.~\ref{sec:3_1}).

The PIV setup required additional considerations, as the maximum laser frequency of \SI{15}{\hertz} is smaller than the maximum rotation frequency of \SI{83.3}{\hertz}. To overcome the lack of temporal resolution, the images were acquired with a temporal undersampling strategy, using a second Arduino. This second Arduino tracked the number of rotor revolutions $N_\mathrm{rev}$, since the start of the transients and then issued a trigger on revolutions with $N_\mathrm{rev} \bmod 6 = k$, where $k$ is an integer between 0 and 5. The step response cycle was repeated at fixed $k$ until 500 image pairs were acquired. Afterward, the index $k$ was incremented until the entire transient response was covered; more details can be found in \cite{Ratz2026d}.

\begin{figure}
	\centering
	\includegraphics[width=\figsingle]{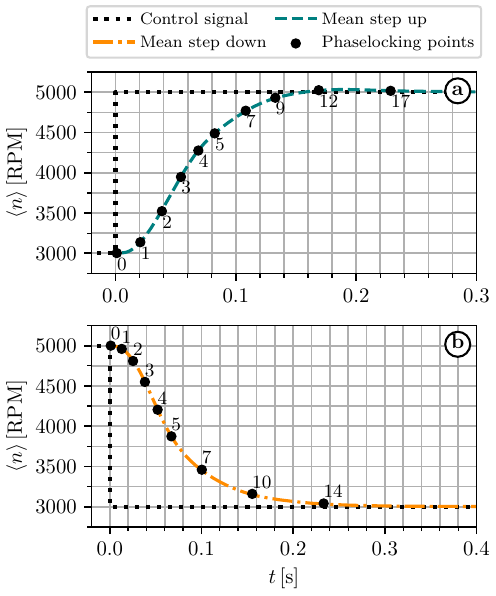}
	\caption{System response to a step command (dotted) during the acceleration (\textbf{a}, dashed) and deceleration (\textbf{b}, dash dotted) for $\Theta = \SI{10}{\degree}$. The markers are the PIV phase-locking points, with annotations denoting the number of revolutions $N_\mathrm{rev}$ since the start of the transient}
	\label{fig:phaselocking_points}
\end{figure}

An example of the system response in the rotational speed for $\Theta = \SI{10}{\degree}$ is shown in Fig.~\ref{fig:phaselocking_points}, together with the phase-locking points as markers, where the annotation gives the number of revolutions since the start of the transient. For both steps, the 10 to \SI{90}{\percent} rise and fall time is on the order of \SI{0.1}{\second}. The motor torque and ESC limit the maximum acceleration, and active braking and propeller drag limit the maximum deceleration. The step down lasts approximately \SI{40}{\percent} longer than the step up for $\Theta = \SI{5}{\degree}$ but only \SI{20}{\percent} at $\Theta = \SI{10}{\degree}$, as higher drag at higher pitch shortens the deceleration.

Table~\ref{tab:exp_params} summarizes the operating conditions between 3000 and \SI{5000}{\rpm}, with $\langle \cdot \rangle$ denoting an ensemble average over all repetitions. The table provides the advance ratio $J = U_\infty / (D\,\langle n \rangle/60)$, relating free-stream velocity to blade velocity. The rise and fall times are given in terms of chord lengths traveled by the \SI{60}{\percent} span section, defined as:
\begin{align}
	\langle\tau\rangle (t) = \frac{1}{c}\int_0^t \sqrt{\langle u \rangle_\mathrm{blade}^2(t^\prime) + U_\infty^2} \mathrm{d}t^\prime\,,
\end{align} with $c$ the chord and $\langle u \rangle_\mathrm{blade} = \langle \Omega \rangle r = 2 \pi \langle n \rangle r/60$ the blade velocity at the radius $r$ and $\Omega$ is the angular velocity. The rise and fall times are defined as the time between 10 and \SI{90}{\percent} of the initial and final rotational speed.
	
	The chord-based sectional Reynolds number
\begin{align}
\mathrm{Re}_c = \frac{\sqrt{\langle u \rangle_\mathrm{blade}^2 + U_\infty^2}\,c}{\nu}\,,
\end{align} with $\nu = 1.51 \times 10^{-5}\,\si{\meter^2\per\second}$ the kinematic viscosity from Sutherland's law, ranges from 5.01 to $8.18 \times 10^4$. The maximum non-dimensional acceleration
\begin{align}
\left\vert \frac{c\,\langle a \rangle_\mathrm{blade}}{\langle u \rangle_\mathrm{blade}^2}\right\vert\,,
\end{align} with $\langle a \rangle_\mathrm{blade}$ the blade acceleration remains below 0.005. Such values are usually viewed as quasi-steady, but similar accelerations were found to cause LSB hysteresis on airfoils and wings \citep{Toppings2023,Toppings2024,Toppings2025}. 
	
\section{Data processing and data reduction}
\label{sec:3}

\subsection{Aerodynamic loads}
\label{sec:3_1}

The thrust and rotational speed in steady conditions were time-averaged. The thrust and rotational speed in transient conditions were ensemble averaged by averaging data obtained at the same time $t$ since the start of the transient. The averaged signals were additionally low-pass filtered with a third-order Butterworth filter with a cut-off frequency of \SI{30}{\hertz}, applied forward and backward to obtain zero phase, to suppress noise due to vibrations in the test stand. The ensemble averages provide thrust $\langle T \rangle (t)$ and rotational speed $\langle n \rangle (t)$ as a function of time, where a cubic spline interpolation was used to upsample the rotational speed to the temporal resolution of the thrust.

The resulting averages were used to compute the thrust coefficient:
\begin{align}
	\langle C_T \rangle = \frac{\langle T \rangle}{\rho \pi R^2 (\langle \Omega \rangle R)^2} \,,
\end{align} where $\rho$ is the density of air and $\pi R^2$ the rotor disk area. The steady thrust coefficients were fitted with a third-order polynomial to give a continuous expression as a function of rotational speed $n$. The relative difference between transient and steady conditions was then evaluated as:
\begin{align}
	\label{eq:rel_ct}
	\Delta \langle C_{T} \rangle(n) = \frac{\langle C_T \rangle^\mathrm{tr}(n) - \langle C_T \rangle^\mathrm{st}(n)}{\langle C_T \rangle^\mathrm{st}(n)}\,,
\end{align} where the superscripts correspond to `transient' and `steady' measurement conditions.

Following \cite{Ratz2026d}, the uncertainty of $\Delta \langle C_T\rangle$ was estimated from the finite sample size, temperature drift, and filter cut-off. The resulting values ranged from 0.07 to \SI{2.60}{\percent} at \SI{95}{\percent} confidence level across all conditions. The uncertainty due to variations in wind tunnel speed was estimated to be much smaller, and the fan speed was adjusted continuously to account for long-term drift during continuous operation.

\subsection{Particle image/tracking velocimetry}
\label{sec:3_2}

After acquisition, an ensemble of uncorrelated image pairs was available for each steady rotational speed and phase-locking point. Extensive pre-processing was required because the blade position varied in the image plane. Cycle-to-cycle variations from the ESC caused jitter in the $x$-direction, while load-induced elastic twisting and bending displaced the blade in the $y$-direction. Pre-processing corrected these positional variations and removed reflections from the background and propeller surface.

Pre-processing began by subtracting the minimum background across each ensemble. The images were then aligned in the image plane by cross-correlating the trailing-edge region of each image with a global reference image. A pixel-wise mean of the aligned images provided the propeller-surface reflection. Fitting the propeller’s sectional geometry to this reflection yielded the vertical displacement and twist of the blade. Each image was then normalized by the mean image, and a sliding mean filter with a seven-image window was subtracted pixel by pixel. To limit the effect of laser flare on cross-correlation, a region within \SI{15}{\pixel} of the detected propeller surface was masked. Further details of the pre-processing procedure are provided in \cite{Ratz2026d}.

The pre-processed ensembles were analyzed with the open-source PIV software PaIRS \citep{Paolillo2024} using a multi-pass scheme, window deformation \citep{Scarano2000}, weighting windows \citep{Astarita2007}, and adaptive resolution \citep{Astarita2009}. The interrogation-window size decreased from $\SI{128}{\pixel} \times \SI{128}{\pixel}$ to $\SI{32}{\pixel} \times \SI{32}{\pixel}$ in three passes, with \SI{75}{\percent} overlap in the final pass. At each pass, outliers were identified using a median test \citep{Westerweel2005} and replaced by interpolation.

PTV used similar pre-processing, but with a sliding minimum filter and a surface mask of \SI{10}{\pixel}. Following \cite{Heyman2019}, particle images were segmented by applying a difference-of-Gaussians filter to each image, tuned to highlight objects approximately \SI{3}{\pixel} in size \citep{Gonzalez2017}. Candidates in the filtered images had to exceed an intensity of 40 counts. Because the high magnification produced large particle images, only the brightest candidate within a \SI{2}{\pixel} radius was retained.

Because only two images were available, particle pairing used the PIV field from each snapshot as a predictor \citep{Keane1995}. A nearest-neighbor search matched the particles. A match was accepted only if forward and backward tracking identified the same nearest neighbor and the difference between the predicted and observed positions fell below a specified threshold. The threshold was \SI{3.0}{\pixel} near the surface, \SI{3.5}{\pixel} in the wake, and \SI{2.5}{\pixel} elsewhere. This procedure produced a particle cloud for each image pair from which outliers were removed using a median test within a radial neighborhood \citep{Westerweel2005}.

\subsection{Radial basis function regression}
\label{sec:3_3}
	
The scattered velocity data were processed using (RBF) regression to reconstruct the mean flow and the instantaneous velocity fluctuations within each ensemble. These fluctuation fields were then used for modal analysis and to compare steady and transient wakes. Following \cite{Tirelli2023b}, the mean flow was first regressed using the full ensemble, after which the velocity fluctuations were regressed for each snapshot. The analytical representation of the velocity fields allows direct computation of spatial derivatives and inner products, enabling a meshless POD of the vorticity fluctuations \citep{Tirelli2025a}.
	
In both regressions, each velocity component was approximated as a linear combination of $n_\mathrm{b}$ compactly supported RBFs:
\begin{equation}
	\label{eq:rbf_approx}
	\begin{aligned}
		f(\boldsymbol{x}) &\approx \sum_{m=1}^{n_\mathrm{b}} \mathbf{w}_m\,\gamma_m(\boldsymbol{x})\,,\\
		\gamma_m(\boldsymbol{x}) &= \left(1-(\boldsymbol{x}-\mathbf{X}_{\mathrm{c},m})^\T \mathbf{H}_m (\boldsymbol{x}-\mathbf{X}_{\mathrm{c},m})\right)^5_+\,,
	\end{aligned}
\end{equation}
where $\mathbf{w}_m$ is the weight of the $m$-th RBF, $\mathbf{X}_{\mathrm{c},m}$ is the collocation point, and $(a)_+=\max(a,0)$ denotes the positive part of a function. The symmetric positive-definite matrix $\mathbf{H}_m$ sets the size and the shape of the support of each RBF. Following \cite{Rigutto2026}, anisotropy was introduced through $\mathbf{H}_m$ by making the RBFs narrower in the direction of the largest spatial gradient. This anisotropy allows to handle the thin blade wake, while isotropic RBFs were used for the regression of the instantaneous fluctuations.

In both cases, the weights were computed by regularized least squares on the scattered data.
Table~\ref{tab:rbf_settings} summarizes the settings of the two regressions.

\begin{table*}[t]
	\caption{\label{tab:rbf_settings} Settings of the RBF regressions of the mean flow and velocity fluctuations}
	\centering
	\begin{tabular}{@{}lll@{}}
		\hline
		\hline\\[-0.25cm]
		& Mean flow & Fluctuations \\[0.1cm]
		\hline\\[-0.25cm]
		Collocation & Poisson disk, spacing $0.003$ to $0.030\,c_x$ & Halton sequence, 1.5 particles per point \\
		Support & Ellipse, aspect ratio $\leq 4$, value 0.9 at the nearest point & Circle, 40 particles on average \\
		Tikhonov & $10^{-3}$ & $10^{-2}$ \\
		Penalty & Gradient, $10^{-2}$ & Curvature, $0.09$ \\
		Maximum condition number & $\leq 10^{10}$ & $\leq 10^{6}$ \\[0.1cm]
		\hline
		\hline
	\end{tabular}
\end{table*}
	
The mean flow was reconstructed from the scattered velocity data pooled across all snapshots within an ensemble. Compared with conventional binning approaches, which average velocity data over local regions \citep[see, e.g.,][]{Kaehler2012b, Agueera2016, Raiola2020}, RBF regression converges faster statistically and provides an analytical representation of the flow field \citep{Ratz2024}. The distribution of the collocation points and the geometry of the RBF supports were adapted to the local velocity gradients \citep{Rigutto2026}. The gradients were estimated at \num{20000} points using local quadratic fits to \num{5000} neighboring data points, and the resulting gradient field was smoothed. Based on this field, \num{2000000} training points were selected from the ensemble, favoring regions of strong gradients, and the collocation points were distributed using variable-density Poisson disk sampling \citep{Dwork2021}. The two velocity components were regressed separately using the same basis, tailored to each ensemble. In addition to Tikhonov regularization, gradients were penalized in regions corresponding to the lowest \SI{95}{\percent} of the estimated gradient magnitudes. Overfitting was assessed by comparing the regression errors on the training set and a test set of \num{200000} data points.
	
The reconstructed mean flow was expressed in the moving-blade reference frame by subtracting the blade velocity from the horizontal velocity component $\langle u \rangle$, and both velocity components were normalized by the ensemble-averaged blade velocity. The origin of the coordinate system $(x/c_x,y/c_x)$ was placed at the trailing edge, with $c_x$ denoting the chord length projected onto the $x$-axis.
	
The instantaneous velocity fluctuations were obtained by subtracting the reconstructed ensemble mean from the scattered velocity data in each snapshot. Before regression, particle positions were rotated and translated to have a common blade position across all cases, accounting for the bending and twisting identified during pre-processing. The velocity components themselves were not rotated, as the vorticity error due to rotation was estimated to be below \SI{0.1}{\percent}. For each pitch offset, a common RBF basis was used across all snapshots and operating conditions to accelerate the subsequent POD computation.
    
The number of basis functions was set using the average number of particles per snapshot in the steady reference case at \SI{3000}{\rpm}: $n_\mathrm{p}\approx\num{24500}$ and \num{20200} for $\Theta=5$ and \SI{10}{\degree}, respectively. Setting $n_\mathrm{p}/n_\mathrm{b}=1.5$ gave $n_\mathrm{b}\approx\num{16600}$ and \num{13600} RBFs, respectively, with collocation points distributed using a Halton sequence. The RBFs had circular supports of uniform radius, chosen to contain an average of 40 particles. The number of particles per snapshot varied by up to \SI{50}{\percent} relative to the reference case.

To prevent overfitting and account for gaps in the instantaneous fields, the regression included Tikhonov and curvature regularization, the latter penalizing the Frobenius norm of the Hessian of the reconstructed field at all collocation points. The resulting RBF representation provided an analytical expression for the out-of-plane vorticity fluctuations:
\begin{equation}
\begin{aligned}
		\omega_z^\prime(\boldsymbol{x},\mathbf{t}_i) \approx
		\sum_{m=1}^{n_\mathrm{b}}&
		\mathbf{w}_{v,m}(\mathbf{t}_i)\,\partial_x\gamma_m(\boldsymbol{x}) -\mathbf{w}_{u,m}(\mathbf{t}_i)\,\partial_y\gamma_m(\boldsymbol{x})\,,
\end{aligned}
\end{equation} where $i=1,\dots,n_\mathrm{t}$ indexes the $n_\mathrm{t}$ statistically independent snapshots in an ensemble, and $\mathbf{w}_{u,m}(\mathbf{t}_i)$ and $\mathbf{w}_{v,m}(\mathbf{t}_i)$ are the RBF weights for the two velocity components at index $i$. All regressions were performed using the open-source SPICY package \citep{Sperotto2024a}.
	
\subsection{Modal analysis and wake similarity}
\label{sec:3_4}

The vorticity fluctuations of each ensemble were decomposed using POD, after subtracting the ensemble mean of the RBF weights to ensure zero-mean fluctuations:
\begin{align}
    \label{eq:pod_expression}
    \omega_z^\prime(\boldsymbol{x},\mathbf{t}_i) =
    \sum_r \sigma_r \phi_r(\boldsymbol{x}) \boldsymbol{\Psi}_r(\mathbf{t}_i)\,,
\end{align}
where $\sigma_r$ is the $r$-th singular value, and $\phi_r(\boldsymbol{x})$ and $\boldsymbol{\Psi}_r(\mathbf{t}_i)$ are the corresponding spatial and ensemble modes. The ensemble modes carry no temporal information because the snapshots within each ensemble are not time-resolved. The integration domain of the POD, $\Omega_\mathrm{D}$, extends from $x/c_x=-0.5$ to $0.4$ for $\Theta=\SI{5}{\degree}$ and to $0.5$ for $\Theta=\SI{10}{\degree}$, and from $y/c_x=-0.5$ to $0.4$ for both cases, excluding the blade and its shadow. The decomposition was performed in a meshless framework \citep{Tirelli2025a}: spatial inner products were evaluated directly from the RBF representation, exploiting the basis shared across all snapshots and ensembles at a given pitch angle, as in \cite{Ratz2026a}. A separate set of spatial modes and singular values was obtained for each steady rotational speed and phase-locking point. The fraction $\sigma_r^2/\sum_s \sigma_s^2$ quantifies the relative contribution of mode $r$ to the enstrophy associated with the out-of-plane vorticity fluctuations.

The similarity between two ensembles, A and B, at the same pitch offset was quantified using a cosine similarity of the spatial covariance, the RV coefficient \citep{Escoufier1973,Robert1976}. For a given ensemble A of $n_{\mathrm{t,A}}$ snapshots, the spatial covariance kernel is defined as
\begin{align}
    \label{eq:cov_kernel}
    \mathcal{C}_\mathrm{A}(\boldsymbol{x},\boldsymbol{x}^\prime)
    = \frac{1}{n_{\mathrm{t,A}}-1} \sum_{i=1}^{n_{\mathrm{t,A}}} \omega_{z,\mathrm{A}}^\prime(\boldsymbol{x},\mathbf{t}_i) \omega_{z,\mathrm{A}}^\prime(\boldsymbol{x}^\prime,\mathbf{t}_i)\,,
\end{align}
with an analogous definition for ensemble B. The RV coefficient reads
\begin{align}
    \label{eq:rv_coeff}
    \mathrm{RV}_\mathrm{bias}(\mathrm{A},\mathrm{B}) &= \frac{\langle \mathcal{C}_\mathrm{A},\mathcal{C}_\mathrm{B}\rangle_\mathrm{HS}}{\|\mathcal{C}_\mathrm{A}\|_\mathrm{HS}\|\mathcal{C}_\mathrm{B}\|_\mathrm{HS}}\,,
\end{align}
where the inner product in \eqref{eq:rv_coeff} is the Hilbert-Schmidt inner product with the associated norm $\|\mathcal{C}_\mathrm{A}\|_\mathrm{HS}
=\langle \mathcal{C}_\mathrm{A},\mathcal{C}_\mathrm{A}\rangle_\mathrm{HS}^{1/2}$. The subscript refers to a bias in the denominator, that is corrected below.

Instead of evaluating \eqref{eq:rv_coeff} directly, the RV coefficient was computed through the cross-ensemble Gram matrix
$\mathbf{K}_\mathrm{AB}\in \mathbb{R}^{n_{\mathrm{t,A}}\times n_{\mathrm{t,B}}}$,
whose entries are computed via
\begin{align}
    \label{eq:gram}
    \mathbf{K}_\mathrm{AB}[i,j] =
    \langle \omega_{z,\mathrm{A}}^\prime(\boldsymbol{x}, \mathbf{t}_i),
    \omega_{z,\mathrm{B}}^\prime(\boldsymbol{x}, \mathbf{t}_j)
    \rangle_{\Omega_\mathrm{D}}\,.
\end{align}
The Gram matrices are computationally more convenient because their dimensions are determined by the number of snapshots rather than by the typically much larger number of points required to discretize the covariance kernels. Substituting \eqref{eq:cov_kernel} into the numerator of \eqref{eq:rv_coeff}
and rearranging the summations yields
\begin{align}
    \label{eq:cov_product}
    \langle \mathcal{C}_\mathrm{A},\mathcal{C}_\mathrm{B}\rangle_\mathrm{HS} =
    \frac{\|\mathbf{K}_\mathrm{AB}\|_\mathrm{F}^2}
    {(n_{\mathrm{t,A}}-1)(n_{\mathrm{t,B}}-1)}\,,
\end{align}
where $\|\cdot\|_\mathrm{F}$ denotes the Frobenius norm. The terms in the denominator of \eqref{eq:rv_coeff} are obtained analogously from the within-ensemble Gram matrices $\mathbf{K}_\mathrm{AA}$ and $\mathbf{K}_\mathrm{BB}$. Hence, the computation of the RV coefficient requires only spatial inner products between snapshots, which can be evaluated directly from their RBF representations.

Using the POD expansion \eqref{eq:pod_expression} and the orthonormality of the ensemble modes, the squared Frobenius norm of the cross-ensemble Gram matrix becomes
\begin{align}
    \label{eq:gram_pod}
    \|\mathbf{K}_\mathrm{AB}\|_\mathrm{F}^2 =
    \sum_{r,s}
    \sigma_{\mathrm{A},r}^2
    \sigma_{\mathrm{B},s}^2
    \langle \phi_{\mathrm{A},r},
    \phi_{\mathrm{B},s}\rangle_{\Omega_\mathrm{D}}^2\,,
\end{align}
while $\|\mathbf{K}_\mathrm{AA}\|_\mathrm{F}^2 =
\sum_r \sigma_{\mathrm{A},r}^4$, and similarly for B.
The RV coefficient thus compares the spatial structures of the two ensembles through their squared modal overlaps, weighted by their respective contributions to the fluctuation enstrophy, without requiring a one-to-one correspondence between the modes. Moreover, the coefficient is insensitive to the overall amplitude of the fluctuations and attains unity for nonzero proportional covariance operators. All modes were retained in the computation of the RV coefficients presented in Sec.~\ref{sec:4}.

Finally, a bias correction was applied to the RV coefficient to account for the finite number of snapshots in each ensemble. For independent ensembles of independent and identically distributed snapshots, the numerator of \eqref{eq:rv_coeff} is an unbiased estimator of the inner product between the underlying covariance operators, whereas the terms in the denominator overestimate their squared norms on average. Following \cite{Himeno2014}, these squared norms were replaced by their unbiased estimators $\| \mathcal{C}_\mathrm{A}\|_\mathrm{unb}^2$ and $\| \mathcal{C}_\mathrm{B}\|_\mathrm{unb}^2$, yielding the corrected coefficient
\begin{align}
    \label{eq:rv_corr_c}
    \mathrm{RV}(\mathrm{A},\mathrm{B}) = \frac{1}
    {(n_{\mathrm{t,A}}-1)(n_{\mathrm{t,B}}-1)}
    \frac{\|\mathbf{K}_\mathrm{AB}\|_\mathrm{F}^2}{\sqrt{\| \mathcal{C}_\mathrm{A}\|_\mathrm{unb}^2 \, \| \mathcal{C}_\mathrm{B}\|_\mathrm{unb}^2}}\,,
\end{align}
with
\begin{equation}
    \label{eq:rv_trace}
    \begin{aligned}
    \| \mathcal{C}_\mathrm{A}\|_\mathrm{unb}^2 &=
    \frac{1}{n_{\mathrm{t,A}}(n_{\mathrm{t,A}}-2)(n_{\mathrm{t,A}}-3)}
    \bigg[(n_{\mathrm{t,A}}-2)\|\mathbf{K}_\mathrm{AA}\|_\mathrm{F}^2\\
    &+ \frac{\mathrm{tr}(\mathbf{K}_\mathrm{AA})^2}{n_{\mathrm{t,A}}-1}
    - n_{\mathrm{t,A}}
    \|\mathrm{diag}(\mathbf{K}_\mathrm{AA})\|_2^2
    \bigg]\,,
    \end{aligned}
\end{equation}
where $\mathrm{tr}(\cdot)$ denotes the trace and $\mathrm{diag}(\cdot)$ extracts the diagonal entries of a matrix; the correction for ensemble B is defined analogously. Unlike the biased RV coefficient, $\mathrm{RV}$ is not bounded by unity and was evaluated only between independent ensembles. The results in Sec.~\ref{sec:4} are reported in terms of this corrected coefficient.

The uncertainty of the $\mathrm{RV}$ coefficient was estimated by subsampling without replacement. For each pair of ensembles, $n_\mathrm{s}=300$ snapshots were randomly selected from one ensemble, while the other was kept complete. The coefficient was recomputed from the corresponding Gram matrices after centering the subsampled data, and the procedure was repeated 500 times for each ensemble. The subsampling variance was rescaled by $n_\mathrm{s}/(n_\mathrm{t}-n_\mathrm{s})$ to approximate the variance associated with the full ensemble. The standard error was estimated as the square root of the sum of the two variance contributions. The resulting distributions were approximately Gaussian, giving uncertainties ranging between 0.01 and 0.04 at \SI{95}{\percent} confidence level.
	
\section{Results}
\label{sec:4}

The thrust differences between transient and steady conditions are presented first (Sec.~\ref{sec:4_1}). The steady flow fields at \SI{60}{\percent} radius are then analyzed to show the change in vortex shedding between minimum and maximum rotational speed (Sec.~\ref{sec:4_2}). Finally, the transient flow fields are compared with the steady ones through mean velocity profiles and the RV coefficient (Sec.~\ref{sec:4_3}).
	
\begin{figure}
	\centering
	\includegraphics[width=\figsingle]{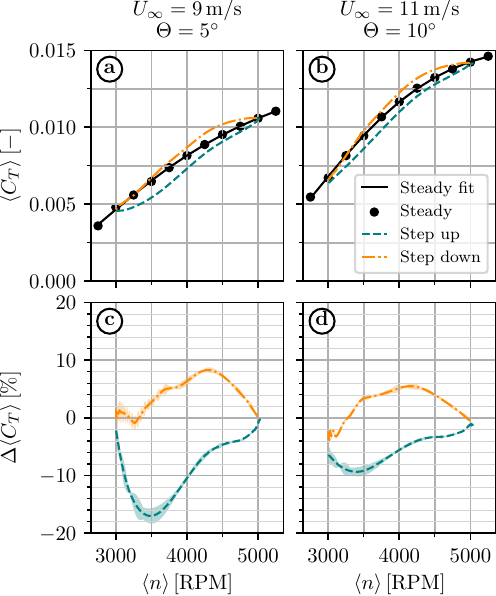}
	\caption{Thrust measurements in steady and transient conditions. Thrust coefficient for $\Theta = \SI{5}{\degree}$ (\textbf{a}) and $\Theta = \SI{10}{\degree}$ (\textbf{b}); relative difference in thrust coefficient, defined in Eq.~\eqref{eq:rel_ct}, for $\Theta = \SI{5}{\degree}$ (\textbf{c}) and $\Theta = \SI{10}{\degree}$ (\textbf{d}). Shaded areas in (\textbf{c},\textbf{d}) indicate \SI{95}{\percent} confidence intervals, and the legend in subfigure (\textbf{b}) applies to all subfigures}
	\label{fig:load_difference}
\end{figure}

\subsection{Aerodynamic loads}
\label{sec:4_1}
 
Figure~\ref{fig:load_difference}(a,b) shows the mean thrust coefficient, $\langle C_T \rangle$, under steady and transient conditions for both propellers. In steady conditions, thrust increases with rotational speed since the local angles of attack increase with decreasing advance ratio. At $\Theta = \SI{10}{\degree}$, thrust is approximately \SI{40}{\percent} higher across the speed range, consistent with the larger pitch angle.
 
\begin{figure*}[t]
	\centering
	\includegraphics[width=\figdouble]{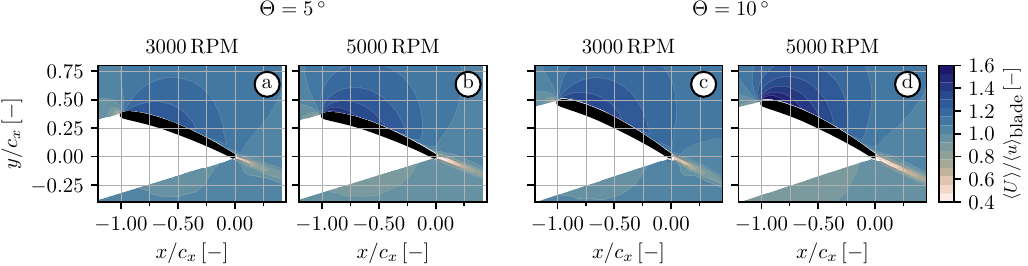}
	\caption{Mean velocity magnitude $\langle U \rangle / \langle u \rangle_\mathrm{blade}$ at minimum (\textbf{a},\textbf{c}) and maximum (\textbf{b},\textbf{d}) rotational speed in steady conditions for $\Theta=5$ and \SI{10}{\degree}}
	\label{fig:min_max_vel}
\end{figure*}
 
\begin{figure*}[t]
	\centering
	\includegraphics[width=\figdouble]{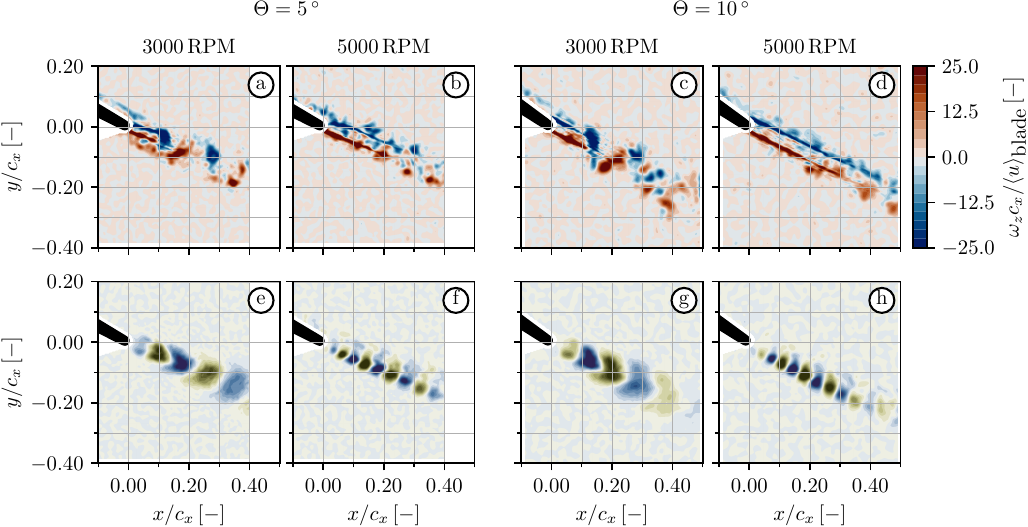}
	\caption{Selected snapshots of the out-of-plane vorticity $\omega_z c_x / \langle u \rangle_\mathrm{blade}$ at minimum (\textbf{a},\textbf{c}) and maximum (\textbf{b},\textbf{d}) rotational speed in steady conditions for $\Theta=5$ and \SI{10}{\degree}. Corresponding leading POD mode of the vorticity fluctuations at the same rotational speeds (\textbf{e}--\textbf{h})}
	\label{fig:min_max_pod_vort}
\end{figure*}
 
\begin{figure*}[t]
	\centering
	\includegraphics[width=\figdouble]{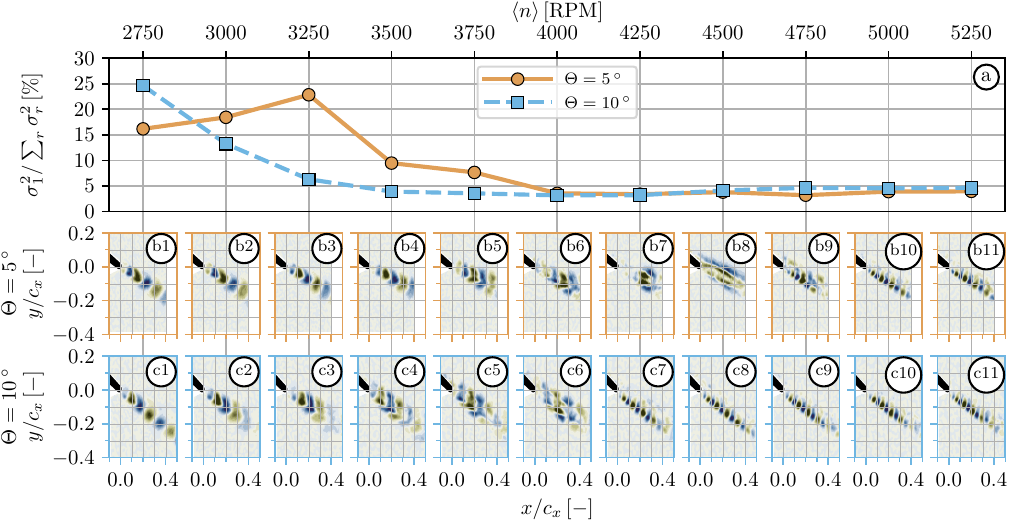}
	\caption{Analysis of the first mode in steady conditions. Percentage contribution to the enstrophy of the vorticity fluctuations $\sigma_1^2 / \sum_r \sigma_r^2$ (\textbf{a}) and spatial structures over the rotational speed for $\Theta = 5$ (\textbf{b1}--\textbf{b11}) and \SI{10}{\degree} (\textbf{c1}--\textbf{c11})}
	\label{fig:rbf_pod_modes_steady}
\end{figure*}
 
The corresponding transient conditions show reduced (increased) thrust for the step up (down). This opposes classic dynamic inflow theory, where the induced velocity lags the blade velocity, resulting in higher (lower) angles of attack during acceleration (deceleration). Figure~\ref{fig:load_difference}(c,d) quantifies the discrepancies through the relative difference \eqref{eq:rel_ct} between the transient thrust coefficients and the third-order polynomial fit in steady conditions. The step up shows the largest differences, reaching a respective maximum of $-17$ and $\SI{-9}{\percent}$ for $\Theta = 5$ and \SI{10}{\degree} around \SI{3500}{\rpm}. In comparison, the largest differences during the step down are 8 and \SI{5}{\percent}, respectively. This trend in magnitude and sign, which opposes inflow theory, was also observed on the same propeller in hovering conditions \citep{Ratz2026d} and linked to the separation state over the blade. Similar behavior for ramp changes of Reynolds number and pitch of airfoils \citep{Toppings2024,Toppings2025} and for surging airfoils \citep{Greenblatt2023,Jardin2026} was linked to delayed/promoted separation in transient conditions.

Intermittency of an attaching and separating boundary layer can result in thrust oscillations for airfoils \citep{Zaman1989,Broeren2001,Almutairi2010}. For the present data, the r.m.s. thrust fluctuations showed no clear trend. The r.m.s. values increased approximately linearly with rotational speed in both steady and transient conditions, consistent with the greater blade loading at higher thrust. Peaks, as for airfoils, were not observed; the curves are therefore omitted.
 
\begin{figure*}[t]
	\centering
	\includegraphics[width=0.7\figdouble]{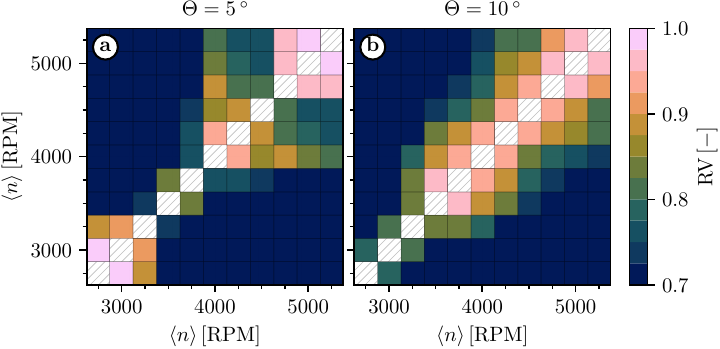}
	\caption{RV coefficients of the wake enstrophy between steady conditions for $\Theta = 5$ (\textbf{a}) and $\Theta = \SI{10}{\degree}$ (\textbf{b}). The diagonal is blank because bias correction requires independent ensembles (see Sec.~\ref{sec:3_4}). Values are clipped to the range 0.7--1.0 for readability}
	\label{fig:rv_steady}
\end{figure*}

\subsection{Steady flow conditions}
\label{sec:4_2}

The analysis of steady flow conditions establishes a reference for the subsequent characterization of the transient wakes. The analysis focuses on the blade section at $r/R=0.6$, noting that spanwise variations in blade geometry and local flow conditions may lead to separation and reattachment at different advance ratios along the blade.

Figure~\ref{fig:min_max_vel} shows the mean velocity magnitude $\langle U \rangle$ at 3000 and \SI{5000}{\rpm}. At both speeds, the $\Theta=\SI{10}{\degree}$ case has a higher velocity maximum over the suction side, consistent with its higher thrust coefficient across the speed range. For both configurations, the velocity maximum and wake deficit increase with rotational speed. At \SI{3000}{\rpm} (Fig.~\ref{fig:min_max_vel}a,c), only a thin region of reduced velocity is visible over the blade, close to the resolution limit set by the surface mask. This region is thicker at \SI{5000}{\rpm} (Fig.~\ref{fig:min_max_vel}b,d), suggesting a change in boundary-layer development. Because the measurements cannot directly resolve separation and reattachment, the associated changes in vortex shedding are examined next.

Figure~\ref{fig:min_max_pod_vort}(a--d) shows instantaneous vorticity fields under the same conditions. At the lowest rotational speed (Fig.~\ref{fig:min_max_pod_vort}a,c), corresponding to the highest advance ratio, the wake exhibits large-scale vortical structures of alternating sign, forming a pattern reminiscent of a von K\'arm\'an vortex street. At the highest speed (Fig.~\ref{fig:min_max_pod_vort}b,d), corresponding to the lowest advance ratio, smaller structures appear along two shear layers. Similar changes in vortex shedding on an advancing propeller have been associated with a transition from separated flow without reattachment at high advance ratios to an (LSB) at low advance ratios \citep{Grande2021,Grande2022}. This interpretation was supported by oil-flow visualization and is consistent with low-Reynolds-number airfoil measurements \citep{Yarusevych2006,Yarusevych2009}.

The leading POD modes of the vorticity fluctuations also show the two shedding regimes (Fig.~\ref{fig:min_max_pod_vort}e--h). At \SI{3000}{\rpm}, both configurations show large-scale vortical structures with similar wavelengths. At \SI{5000}{\rpm}, the structures are smaller, with approximately half the size and wavelength. This agrees with previous measurements on airfoils \citep{Yarusevych2006,Yarusevych2009} and propellers \citep{Grande2021,Grande2022}.

Figure~\ref{fig:rbf_pod_modes_steady} further shows how vortex shedding changes with rotational speed. It presents the relative contribution to fluctuation enstrophy (Fig.~\ref{fig:rbf_pod_modes_steady}a) and spatial structure (Fig.~\ref{fig:rbf_pod_modes_steady}b,c) of the leading POD mode. For both configurations, this contribution decreases from about \SI{25}{\percent} at low speeds to about \SI{5}{\percent} at higher speeds. At low speeds, the second mode (not shown) contributes a similar amount and is in spatial quadrature with the first. Together, the two modes capture a large fraction of the fluctuation enstrophy associated with large-scale vortex shedding.

The shedding regime changes at lower rotational speeds for $\Theta=\SI{10}{\degree}$, as indicated by the leading-mode contribution and spatial structure. For $\Theta=\SI{5}{\degree}$, large-scale structures persist from 2750 to \SI{3500}{\rpm} (Fig.~\ref{fig:rbf_pod_modes_steady}b1--b4), followed by an intermediate regime (Fig.~\ref{fig:rbf_pod_modes_steady}b5--b8). Small-scale shedding is established from \SI{4750}{\rpm} (Fig.~\ref{fig:rbf_pod_modes_steady}b9--b11). For $\Theta=\SI{10}{\degree}$, large-scale structures persist to \SI{3000}{\rpm} (Fig.~\ref{fig:rbf_pod_modes_steady}c1,c2), while small-scale shedding is established around \SI{4250}{\rpm} (Fig.~\ref{fig:rbf_pod_modes_steady}c7). By analogy with previous studies, these results suggest a transition from a separated, non-reattaching boundary layer to reattached flow with an LSB \citep{Yarusevych2006,Yarusevych2009,Grande2021,Grande2022}.

For both configurations, the leading-mode contribution reaches a minimum at intermediate speeds, then rises gradually. One possible explanation is intermittent boundary-layer reattachment near the trailing edge. Conditional averaging has identified such intermittency in airfoils near the transition between separated and reattached flow \citep{Toppings2025c}. Coexisting shedding patterns could also reduce the leading-mode contribution. The ensemble is too small to distinguish between these explanations through conditional analysis. However, the modal contributions and spatial structures identify the rotational-speed range over which the shedding regime changes. This range is relevant to assessing departures from quasi-steady behavior during transients.
	
\begin{figure*}[t]
    \centering
    \includegraphics[width=\figdouble]{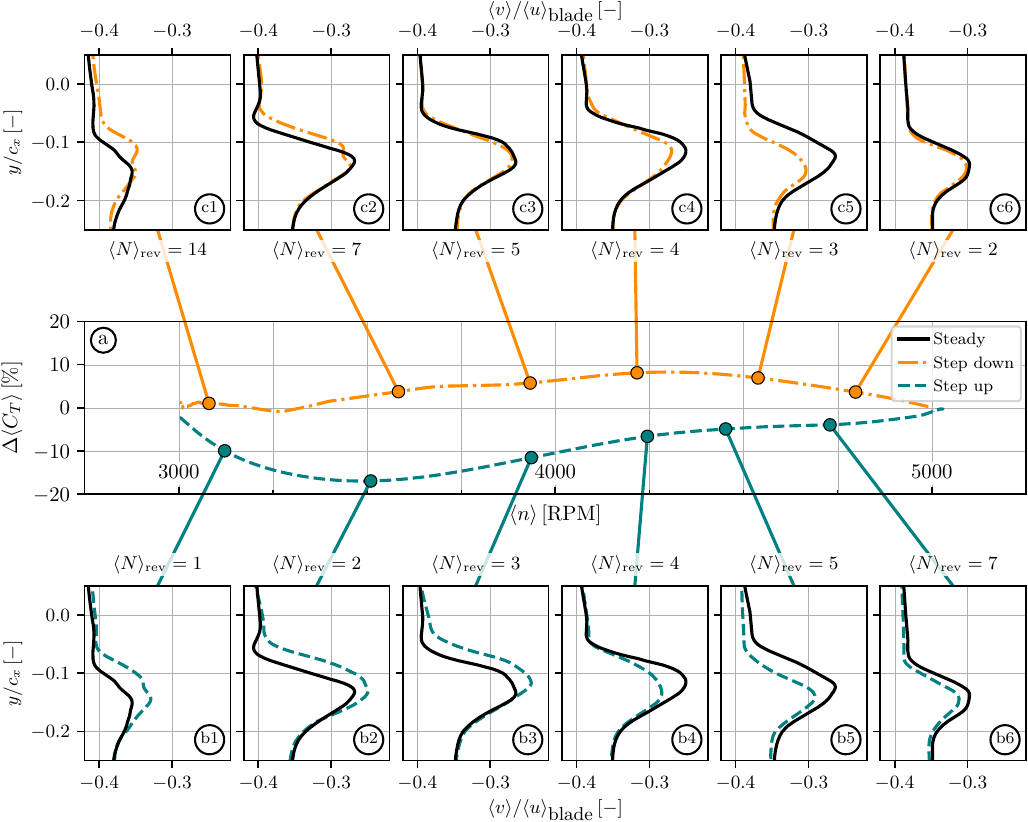}
    \caption{Vertical-velocity profiles, $\langle v \rangle / \langle u \rangle_\mathrm{blade}$, at $x/c_x = 0.35$ for different rotational speeds at $\Theta = \SI{5}{\degree}$. The step-up (\textbf{b1}--\textbf{b6}) and step-down (\textbf{c1}--\textbf{c6}) profiles are shown alongside the thrust difference in (\textbf{a}). The titles give the average number of revolutions $\langle N \rangle_\mathrm{rev}$ since start of the transient. Each steady profile corresponds to the closest available steady rotational speed. The legend in subfigure (\textbf{a}) applies to all subfigures}
    \label{fig:transient_mean_profiles_VPP05}
\end{figure*}

Finally, the RV coefficient was computed among all pairs of steady conditions (Fig.~\ref{fig:rv_steady}) to assess how wake statistics vary with rotational speed. This provides a reference for the subsequent comparison of steady and transient wakes. Diagonal entries are omitted because bias correction requires independent ensembles (see Sec.~\ref{sec:3_4}).

The RV coefficients are consistent with the modal contributions and spatial structures discussed above. For $\Theta=\SI{5}{\degree}$, coefficients exceed 0.9 from 2750 to \SI{3250}{\rpm}, where a few dominant modes describe large-scale vortex shedding with similar spatial wavelengths. For $\Theta=\SI{10}{\degree}$, coefficients in the same range of rotational speeds are lower, consistent with the earlier change in shedding regime and the faster decline in the leading-mode contributions. A similar decline occurs for $\Theta=\SI{5}{\degree}$ between 3500 and \SI{4000}{\rpm}, indicating substantial changes in wake statistics over a relatively small change in rotational speed. At higher rotational speeds, steady wakes become more similar for both configurations; RV coefficients exceed 0.9 even when rotational speeds differ by \SI{500}{\rpm}. The RV coefficient is therefore most sensitive to rotational-speed changes in the range where the shedding regime changes.

\begin{figure*}[t]
    \centering
    \includegraphics[width=\figdouble]{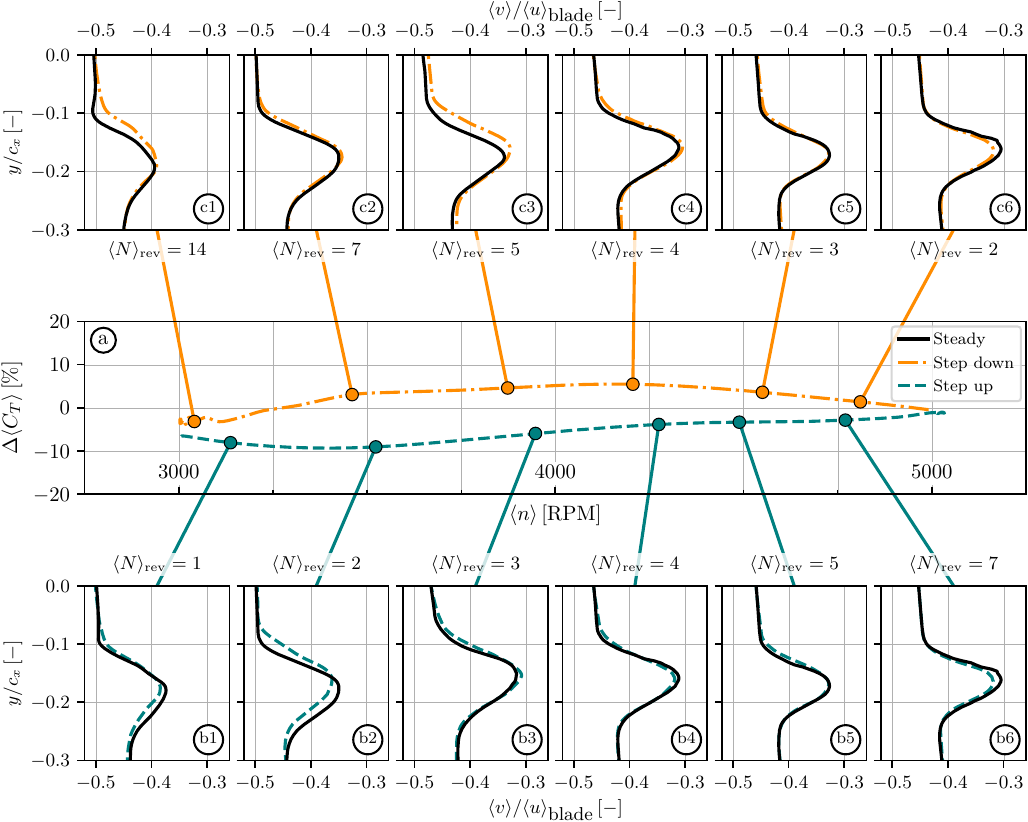}
    \caption{Same as Fig.~\ref{fig:transient_mean_profiles_VPP05} for $\Theta = \SI{10}{\degree}$}
    \label{fig:transient_mean_profiles_VPP10}
\end{figure*}

	\subsection{Transient flow conditions}
\label{sec:4_3}

Figure~\ref{fig:transient_mean_profiles_VPP05} shows mean vertical-velocity profiles for $\Theta=\SI{5}{\degree}$, extracted at $x/c_x=0.35$ in the trailing-edge coordinate system. During the step up, the profile departs from its steady counterpart after one revolution (Fig.~\ref{fig:transient_mean_profiles_VPP05}b1). The downwash is weaker than in steady conditions up to about \SI{4000}{\rpm} (Fig.~\ref{fig:transient_mean_profiles_VPP05}b1--b3), and stronger at higher speeds (Fig.~\ref{fig:transient_mean_profiles_VPP05}b4--b6). The differences diminish toward the end of the step, as the steady profile is recovered. The step down shows the same pattern, but with smaller differences: downwash is stronger at higher speeds (Fig.~\ref{fig:transient_mean_profiles_VPP05}c4,c5), while differences are small or negligible at lower speeds (Fig.~\ref{fig:transient_mean_profiles_VPP05}c1--c3). Thus, at comparable speeds, the wake downwash changes in a similar way during acceleration and deceleration, especially at higher speeds. The thrust deviations, however, have opposite signs (Fig.~\ref{fig:transient_mean_profiles_VPP05}a). Changes in the mean wake at this radial section therefore do not explain the sign of the thrust deviations.

The mean velocity upstream of the blade section (not shown) remains approximately quasi-steady throughout the transients. The rapid adjustment of the induced velocity is also expected from the first-order dynamic inflow model \citep{Pitt1981}, which yields an estimated time constant corresponding to less than 0.4 rotor revolutions, approximately one order of magnitude shorter than the duration of the transients investigated in this work. Within the field of view, departures from quasi-steady conditions are thus observed primarily in the wake.

\begin{figure*}[t]
    \centering
    \includegraphics[width=\figdouble]{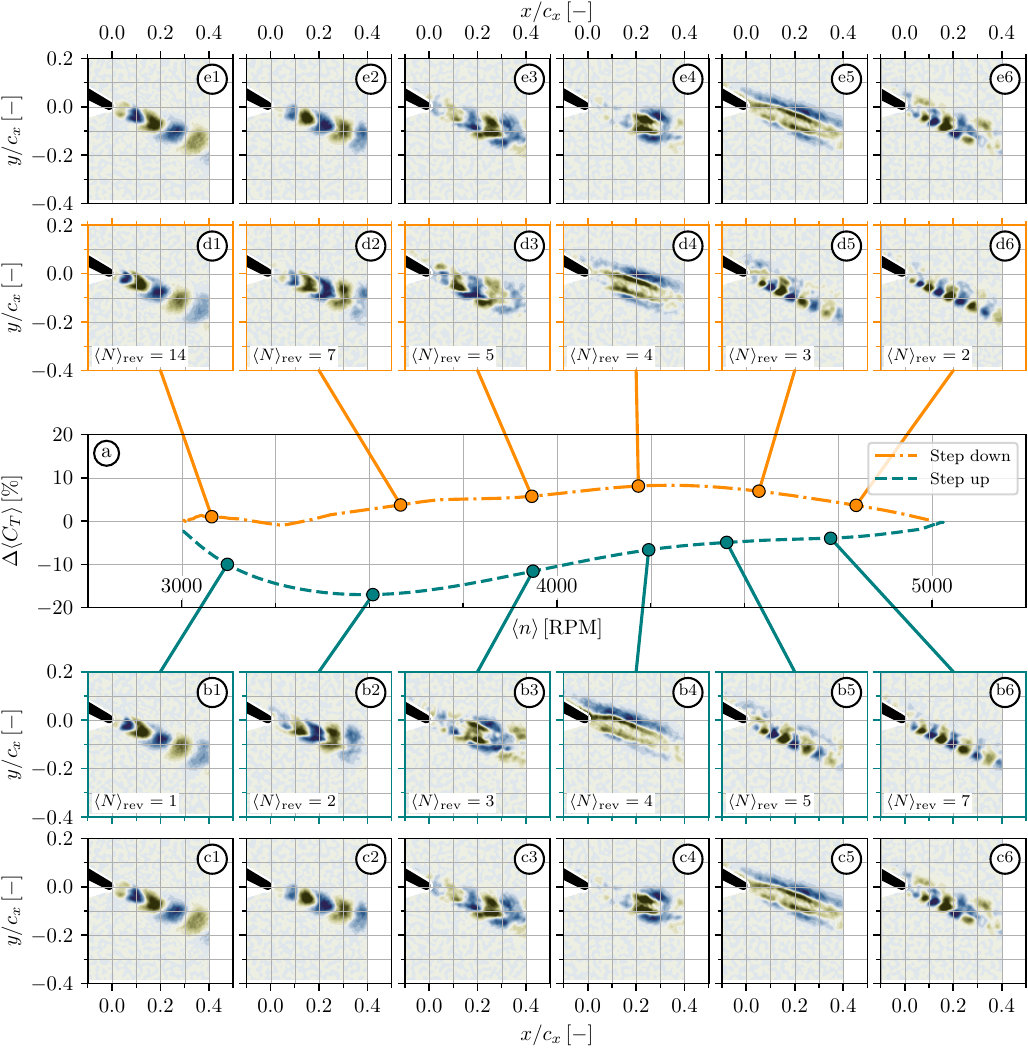}
    \caption{Leading POD modes of vorticity fluctuations at different rotational speeds for $\Theta=\SI{5}{\degree}$. Step-up (\textbf{b1}--\textbf{b6}) and step-down (\textbf{d1}--\textbf{d6}) modes are shown alongside the thrust difference in (\textbf{a}). Each steady mode (\textbf{c1}--\textbf{c6}, \textbf{e1}--\textbf{e6}) corresponds to the closest available steady speed}
    \label{fig:transient_POD_VPP05}
\end{figure*}

\begin{figure*}[t]
    \centering
    \includegraphics[width=\figdouble]{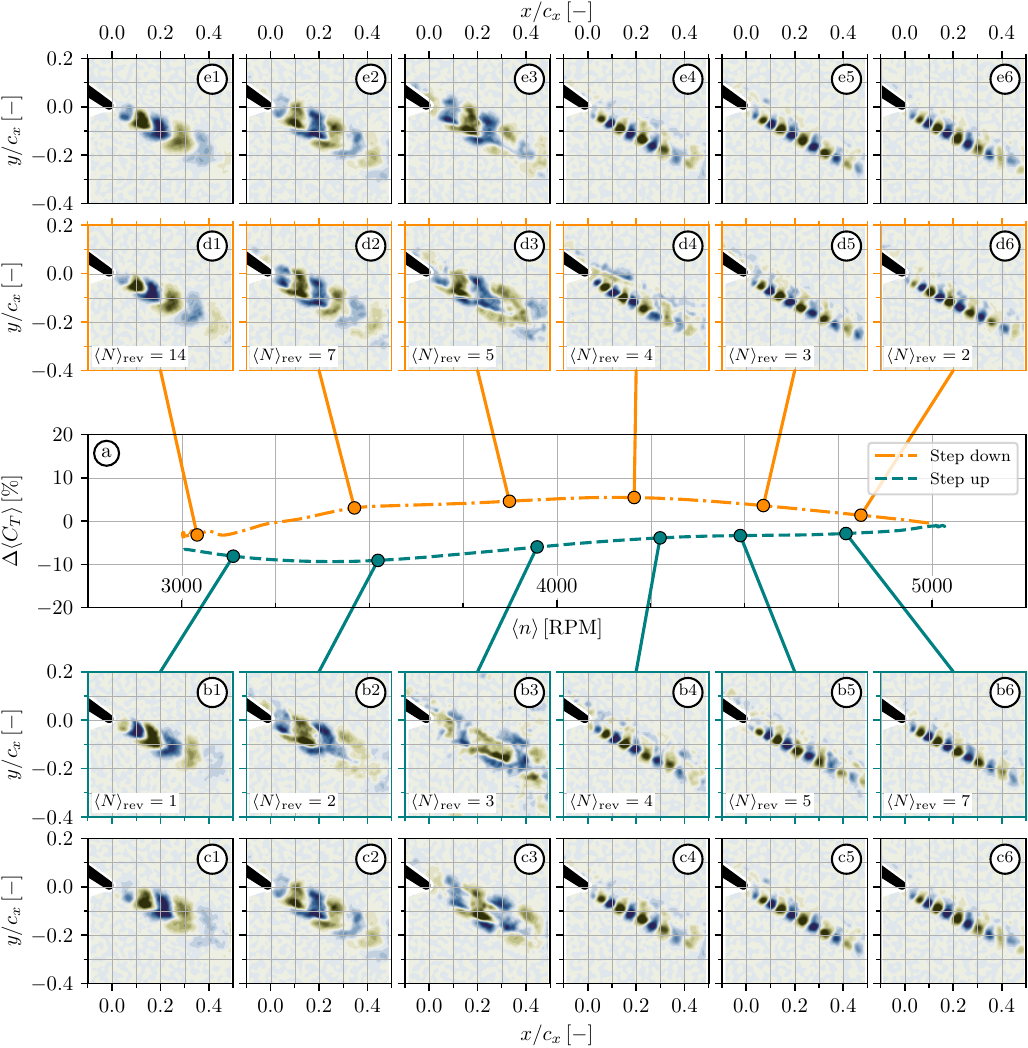}
    \caption{Same as Fig.~\ref{fig:transient_POD_VPP05} for $\Theta=\SI{10}{\degree}$}
    \label{fig:transient_POD_VPP10}
\end{figure*}

\begin{figure*}[t]
    \centering
    \includegraphics[width=0.7\figdouble]{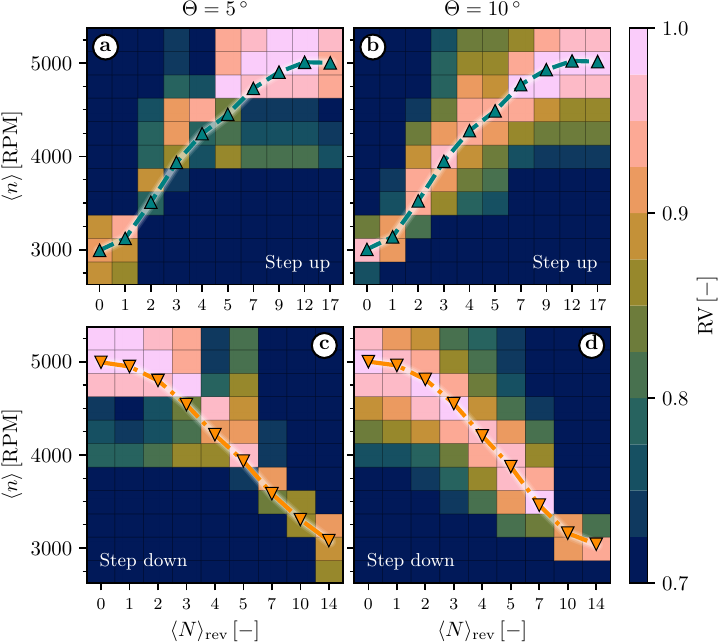}
    \caption{RV coefficients of the wake enstrophy between steady and transient conditions during step up (\textbf{a},\textbf{b}) and step down (\textbf{c},\textbf{d}), for $\Theta=\SI{5}{\degree}$ (\textbf{a},\textbf{c}) and $\Theta=\SI{10}{\degree}$ (\textbf{b},\textbf{d}). The horizontal axis gives revolutions since the transient began; the vertical axis gives steady rotational speed. Markers and lines indicate the transient rotational speed at each revolution. Values are clipped to 0.7--1.0 for readability}
    \label{fig:rv_transient}
\end{figure*}

Figure~\ref{fig:transient_mean_profiles_VPP10} shows the corresponding profiles for $\Theta=\SI{10}{\degree}$, which remain closer to their steady counterparts. The largest differences occur at the second revolution of the step up (Fig.~\ref{fig:transient_mean_profiles_VPP10}b2) and the fifth revolution of the step down (Fig.~\ref{fig:transient_mean_profiles_VPP10}c3), within the speed range where substantial thrust deviations occur. Configurations with larger changes in the mean wake also have larger thrust deviations (Sec.~\ref{sec:4_1}). However, because the configurations differ in both pitch offset and free-stream velocity (Sec.~\ref{sec:2_2}), this difference cannot be attributed to pitch offset alone.

For $\Theta=\SI{5}{\degree}$, the similar departures from steady wake profiles during acceleration and deceleration raise the question of whether the transient wake is delayed relative to the steady flow. Such a delay would make the wake resemble that at a lower steady speed during acceleration and at a higher speed during deceleration. This possibility is examined by comparing transient vortical structures with the steady vortex-shedding regimes described in Sec.~\ref{sec:4_2}.
	
Figure~\ref{fig:transient_POD_VPP05} shows the leading POD modes of the vorticity fluctuations for $\Theta = \SI{5}{\degree}$, at the rotational speeds of the profiles in Fig.~\ref{fig:transient_mean_profiles_VPP05}. At the lowest and highest rotational speeds (Fig.~\ref{fig:transient_POD_VPP05}b1--e1,b6--e6), the transient modes are similar to the steady ones, with matching spatial wavelengths. At the intermediate rotational speeds, the transient modes of both steps show the structures found at higher rotational speeds in steady conditions. Around \SI{3500}{\rpm} (Fig.~\ref{fig:transient_POD_VPP05}b2,d2), the large-scale structures lose their round shape and become tapered, particularly in the center of the wake, as in steady conditions at 3750 and \SI{4000}{\rpm} (Fig.~\ref{fig:rbf_pod_modes_steady}b5,b6). Around \SI{4250}{\rpm} (Fig.~\ref{fig:transient_POD_VPP05}b4,d4), both steps show a shear-layer mode, with structures elongated along the two shear layers, which appears only at \SI{4500}{\rpm} in steady conditions (Fig.~\ref{fig:transient_POD_VPP05}c5,e5). This is not an effect of the mode ordering, since none of the first 20 modes at the other steady rotational speeds show this structure. Around \SI{4500}{\rpm} (Fig.~\ref{fig:transient_POD_VPP05}b5,d5), both steps already show the small-scale shedding that is established from \SI{4750}{\rpm} in steady conditions (Fig.~\ref{fig:transient_POD_VPP05}c6,e6). The change between the two shedding regimes described in Sec.~\ref{sec:4_2} thus occurs at lower rotational speeds during both steps than in steady conditions.

Figure~\ref{fig:transient_POD_VPP10} shows the same comparison for $\Theta = \SI{10}{\degree}$. No comparable trend is found. The start and end conditions again show good agreement between steady and transient conditions, but the modes during acceleration show either quasi-steady behavior (Fig.~\ref{fig:transient_POD_VPP10}b4--e5) or are too chaotic to make out pronounced differences (Fig.~\ref{fig:transient_POD_VPP10}b2--e3). Differences cannot be associated with a higher or a lower steady rotational speed. As for the mean wake profiles, the departures from quasi-steady behavior are thus more pronounced for $\Theta = \SI{5}{\degree}$. The comparison of individual modes is, however, qualitative, and it depends on the ordering of modes with comparable singular values. The RV coefficient removes this dependence, since it compares the complete covariance of the vorticity fluctuations without requiring a one-to-one correspondence between the modes (Sec.~\ref{sec:3_4}).

Figure~\ref{fig:rv_transient} shows the RV coefficients between each transient ensemble and the steady ensembles for the same configuration. As shown in Fig.~\ref{fig:rv_steady}, steady wakes for $\Theta=\SI{5}{\degree}$ are similar at the lowest and highest speeds, and differ most where the shedding regime changes. Accordingly, at the beginning and end of both steps, high RV coefficients extend across about three consecutive steady speeds.

At intermediate speeds, the highest RV coefficient does not correspond to the closest steady speed. From the second to fifth revolution of the step up (Fig.~\ref{fig:rv_transient}a), the maximum shifts toward steady speeds 250--\SI{500}{\rpm} higher than the closest reference, or one to two increments in the steady test matrix. A similar shift occurs during the step down, most clearly at the third and fourth revolutions (Fig.~\ref{fig:rv_transient}c). These shifts occur where steady wake statistics are most sensitive to rotational speed and where substantial thrust deviations are observed.

This displacement is consistent with the leading POD modes, which show structures characteristic of steady wakes at higher rotational speeds. It may also explain the changes in mean downwash. Under steady conditions, normalized wake downwash weakens as rotational speed increases up to about \SI{4250}{\rpm}, then strengthens (Fig.~\ref{fig:transient_mean_profiles_VPP05}). A transient wake resembling a higher-speed steady wake would therefore have weaker downwash at lower speeds and stronger downwash at higher speeds. This pattern is clearest during the step up.

The direction of this shift is notable. If the shedding regime lagged behind the changing rotational speed, the transient wake would resemble a lower-speed steady wake during the step up and a higher-speed one during the step down. Such a lag might be expected from delayed boundary-layer separation and reattachment reported for airfoils and finite wings \citep{Toppings2023,Greenblatt2023,Toppings2024,Toppings2025,Jardin2026}. The present results are consistent with this lag during deceleration. During acceleration, however, the wake resembles steady conditions at speeds the propeller has not yet reached. The wake dynamics therefore cannot be explained by a simple lag relative to steady conditions.

For $\Theta=\SI{10}{\degree}$ (Fig.~\ref{fig:rv_transient}b,d), the highest RV coefficient always corresponds to the closest steady speed. High coefficients also span a wider range of speeds, reflecting the greater similarity of steady wakes for this configuration across most of the range studied (Fig.~\ref{fig:rv_steady}b). No systematic shift in the RV maximum is detected. However, the comparison is less sensitive and does not rule out departures from quasi-steady behavior.

The interpretation of thrust deviations in Sec.~\ref{sec:4_1} draws from observations of airfoils in transient conditions, where acceleration inhibits boundary-layer reattachment, and deceleration promotes it \citep{Greenblatt2023,Toppings2024,Toppings2025,Jardin2026}. If the changes in vortex shedding reflect changes in the boundary layer, this mechanism would favor patterns associated with lower steady speeds during acceleration and higher speeds during deceleration. Measurements at $r/R=0.6$ support this interpretation only during deceleration. However, flow development across radial sections may be coupled, as observed for transient separation and reattachment on finite wings \citep{Toppings2021,Toppings2024}. Future work should examine these spanwise interactions, rotation-induced radial flow, and their effects on local wake dynamics and integrated aerodynamic loads.

Taken together, the three analyses show that, for $\Theta=\SI{5}{\degree}$, the wake during both acceleration and deceleration exhibits features associated with higher-speed steady conditions. Vortex shedding therefore does not simply lag between steady states. The reason these similar wake changes coincide with thrust deviations of opposite sign remains unclear.

\section{Conclusions and perspectives}
\label{sec:5}

This study examined the transient aerodynamics of a propeller operating at low Reynolds numbers during open-loop acceleration and deceleration between 3000 and \SI{5000}{\rpm}. Two configurations were investigated, with additional blade pitch offsets of $\Theta=\SI{5}{\degree}$ and $\Theta=\SI{10}{\degree}$ and free-stream velocities of $U_\infty=9$ and $U_\infty=\SI{11}{\meter\per\second}$, respectively. These conditions were selected to encompass two distinct vortex-shedding regimes over the investigated range of rotational speeds. Thrust measurements and phase-locked particle tracking velocimetry (PTV) at $r/R=0.6$ were used to assess departures from steady conditions.

The thrust coefficient exhibited hysteresis, with lower (higher) thrust during acceleration (deceleration) than in steady conditions. The largest deviations were $-17$ and \SI{8}{\percent} for $\Theta=\SI{5}{\degree}$, and $-9$ and \SI{5}{\percent} for $\Theta=\SI{10}{\degree}$. This hysteresis has the opposite sign to that predicted by dynamic inflow theory, which attributes higher (lower) sectional angles of attack during acceleration (deceleration) to a lag in induced velocity.

Under steady conditions, the wake at $r/R=0.6$ changed from large-scale, bluff-body-like vortex shedding at low rotational speeds to small-scale vortices organized along two shear layers at high rotational speeds. By analogy with previous studies of airfoils and propellers, the two regimes identified through proper orthogonal decomposition (POD) of the vorticity fluctuations are consistent with laminar separation without reattachment at low speeds and reattachment at high speeds. The RV coefficient, which measures similarity between the spatial covariances of vorticity fluctuations across ensembles, showed that steady wake statistics were most sensitive to rotational speed, where the shedding regime changed.

For $\Theta=\SI{5}{\degree}$, the mean wake profiles, leading POD modes, and RV coefficients gave a consistent picture of the transient wake. During both acceleration and deceleration, the wake showed features associated with higher-speed steady conditions. Where the shedding regime changed, the highest RV coefficients corresponded to steady speeds 250--\SI{500}{\rpm} above the closest reference, or one to two increments in the steady test matrix. This shift is consistent with a lag during deceleration, but a lag during acceleration would produce a shift in the opposite direction. The observed evolution therefore cannot be explained by a simple lag relative to steady conditions. For $\Theta=\SI{10}{\degree}$, no systematic shift was detected, neither in the mean nor in the POD.

The configuration with larger departures from quasi-steady wake conditions also showed larger thrust deviations. However, the wake changed in a similar way during acceleration and deceleration, while the thrust deviations had opposite signs. The measurements at $r/R=0.6$ therefore do not explain the observed thrust hysteresis. Three-dimensional flow over the rotating blades may influence the relationship between transient boundary-layer development, vortex shedding, and aerodynamic loading. Future work should examine the effects of acceleration magnitude, the response at different radial sections, spanwise interactions, and rotation-induced radial flow. Measurements at multiple radial locations, together with scale-resolving simulations, could help determine how transient boundary-layer dynamics contribute to aerodynamic loads.

\subsection*{\textbf{Author Contributions}} \textbf{M. Ratz:} Conceptualization, Methodology, Software, Validation, Formal analysis, Investigation, Resources, Data curation, Writing – original draft, Writing – review \& editing, Visualization. \textbf{A. Sciacchitano:} Formal analysis, Investigation, Resources, Writing – original draft, Writing – review \& editing, Supervision, Project administration. \textbf{M. A. Mendez:} Conceptualization, Methodology, Formal analysis, Investigation, Resources, Writing – original draft, Writing – review \& editing, Supervision, Project administration, Funding acquisition.

\subsection*{\textbf{Data Availability}}
The data underlying the results presented in this study are publicly available on Zenodo  \cite{Ratz2026g}.

\subsection*{\textbf{Acknowledgments}}
The authors kindly acknowledge Aren Vardanyan for his help in designing the propeller test rig. The data are visualized using perceptually uniform colormaps to prevent distortion of the data and exclusion of readers with color-vision deficiencies \citep{Crameri2020, Crameri2023}.

\subsection*{\textbf{Funding}}
M.R. is funded by the Fonds de la Recherche Scientifique (F.R.S.-FNRS) through the FRIA grant No. FC57471. The experimental setup and M.A.M.'s contributions are supported by the European Research Council (ERC) under the Horizon Europe programme (Starting Grant No. 101165479, RE-TWIST).

\section*{Declarations}

\subsection*{\textbf{Conflict of Interest}} The authors declare that they have no known competing financial interests or personal relationships that could have appeared to influence the work reported in this paper.

\subsection*{\textbf{Declaration of generative AI and AI-assisted technologies in the manuscript preparation process}}
During the preparation of this work, the authors used Claude (Anthropic), ChatGPT (OpenAI), and Grammarly to improve the readability and language of the manuscript. After using these tools/service, the authors reviewed and edited the content as needed and took full responsibility for the publication’s content.

\bibliography{bibliography}

@Misc{Crameri2023,
	author       = {Crameri, Fabio},
	howpublished = {Zenodo},
	title        = {Scientific colour maps ({V}ersion 8.0.1) [{C}omputer software].},
	year         = {2023},
	copyright    = {MIT License},
	doi          = {10.5281/ZENODO.8409685},
	language     = {en},
	publisher    = {Zenodo},
}

@Article{Crameri2020,
	author  = {Crameri, Fabio and Shephard, Grace E. and Heron, Philip J.},
	journal = {Nature Communications},
	title   = {The misuse of colour in science communication},
	year    = {2020},
	pages   = {5444},
	volume  = {11},
	comment = {My favorite reading about colormaps. Proposes perceptually uniform colormaps for all sorts of applications.
	Also an excellent guide on how to choose the colormaps},
	doi     = {10.1038/s41467-020-19160-7},
}

@Article{Toppings2024,
  author    = {Toppings, Connor E. and Yarusevych, Serhiy},
  journal   = {Journal of Fluid Mechanics},
  title     = {Laminar separation bubble formation and bursting on a finite wing},
  year      = {2024},
  issn      = {1469-7645},
  pages     = {A26},
  volume    = {986},
  comment   = {Transients on an airfoil take longer than on a finite wing
They produce ensemble averages based off of 20 runs only.
They conduct slices and span-wise measurements of both the wing and the airfoil.
When the flow reattaches, it is not visible in the span-wise measurements of the re-attached flow state (high Reynolds) since the bubble becomes too thin.
When the flow reattaches, the uv Reynolds stress becomes larger},
  doi       = {10.1017/jfm.2024.321},
  publisher = {Cambridge University Press (CUP)},
}

@Article{Li2024b,
	author   = {Xiangtian Li and Han Wu and Yuhong Li and Peng Zhou and Siyang Zhong and Xin Zhang and Zhaokai Ma},
	journal  = {AIAA Journal},
	title    = {Experimental {S}tudy of the {E}ffect of {B}oundary-{L}ayer {T}ransition on {R}otor {A}eroacoustics},
	year     = {2024},
	number   = {5},
	pages    = {1974--1981},
	volume   = {62},
	comment  = {Use temperature sensitive paint (TSP) to study boundary layer transition over propelers, coupled with noise measurements
	Give nice references on how broadband noise is caused by the boundary layer features
	Very nice analysis of where the transition happens over the blade, at different profiles.
	The blade is investigated untripped and with zigzag strip
	Rotor diameter 1m, rpm 600 to 1800, Reynolds 10**5 - 3.7*10**5
	Validate their transition identification technique with the flow over a normal wing},
	doi      = {10.2514/1.J063785},
}

@InProceedings{Chance2026,
  author    = {Yannick G. A. Chance and Lourenco Tercio Lima Pereira and Riccardo Zamponi and Daniele Ragni},
  booktitle = {32nd AIAA/CEAS Aeroacoustics Conference},
  title     = {Aeroacoustics of a {S}caled e{VTOL} {R}otor {U}ndergoing {H}armonic {R}otational {V}elocity {C}hanges},
  year      = {2026},
  number    = {AIAA 2026-3515},
  comment   = {Perform sinusodial variations up to a maximum k of 0.01 (similar to us).
Thrust shows almost no hysteresis in hovering conditions.
The non-phasel-locked wake during acceleration is weaker than during acceleration. The time-average lies in the middle},
  doi       = {10.2514/6.2026-3515},
}

@Misc{Ratz2026d,
	author       = {Manuel Ratz and Christophe Schram and A. Sciacchitano and Miguel A. Mendez},
	howpublished = {{arXiv} preprint},
	note         = {Submitted to Aerospace Science and Technology},
	title        = {On the aerodynamics of an accelerating and decelerating propeller in hover at low {R}eynolds numbers},
	year         = {2026},
	doi          = {10.48550/arXiv.2611.07862},
}

@InProceedings{Ratz2026b,
  author    = {Manuel Ratz and Christophe Schram and Andrea Sciacchitano and Miguel Alfonso Mendez},
  booktitle = {Vertical Flight Society’s 82nd Annual Forum \& Technology Display},
  title     = {Experimental {C}haracterization of an {A}ccelerating and {D}ecelerating {P}ropeller at {L}ow {R}eynolds {N}umbers},
  year      = {2026},
  doi       = {10.4050/F-0082-2026-0088},
}

@Article{Grande2021,
  author  = {Grande, Edoardo and Romani, Gianluca and Ragni, Daniele and Avallone, Francesco and Casalino, Damiano},
  journal = {AIAA Journal},
  title   = {Aeroacoustic {I}nvestigation of a {P}ropeller {O}perating at {L}ow {R}eynolds {N}umbers},
  year    = {2022},
  number  = {2},
  pages   = {860--871},
  volume  = {60},
  comment = {Extremely comprehensive experimental investigation of the flow field around a propeller; pressure integration based on Oudheusden (PIV based). They use stereo PIV. They neglect the Reynolds stresses because they found them to not contribute a lot.

Low Reynolds number},
  doi     = {10.2514/1.j060611},
}

@Article{Grande2022,
  author  = {Grande, Edoardo and Ragni, Daniele and Avallone, Francesco and Casalino, Damiano},
  journal = {AIAA Journal},
  title   = {Laminar {S}eparation {B}ubble {N}oise on a {P}ropeller {O}perating at {L}ow {R}eynolds {N}umbers},
  year    = {2022},
  number  = {9},
  pages   = {5324--5335},
  volume  = {60},
  comment = {Followup to Grande2021 where they do a bit more analysis and used more measurements, also of the wake. They compare measurements with a semi-empirical model.

They compute the shedding frequency through the 2D auto correlation function of the instantaneous vorticity field in the wake region. Based on frozen turbulence hypothesis, the shedding frequency is computed with the wavelength from the correlation and the advection velocity from the PIV mean flow.},
  doi     = {10.2514/1.J061691},
}

@Article{Park2020a,
  author  = {Donghun Park and Hojoon Shim and Yunggyo Lee},
  journal = {Journal of Aerospace Engineering},
  title   = {{PIV} {M}easurement of {S}eparation {B}ubble on an {A}irfoil at {L}ow {R}eynolds {N}umbers},
  year    = {2020},
  number  = {1},
  pages   = {04019105},
  volume  = {33},
  comment = {Perform PIV over the suction side of an airfoil at low Reynolds
The RMS strongly increases at the inflection point of the mean velocity profile
Bubble size decreases quickly and travels upstream for increasing AoA
The lowest AoA at which we have a separation bubble depends on the Reynolds number
Their motivation is that a large number of cases was not tested so far, they want to provide a more comprehensive dataset in which the transition and bubble position is identified from PIV directly
They use DEHS in air},
  doi     = {10.1061/(ASCE)AS.1943-5525.0001099},
}

@Article{Khedr2025,
	author    = {Khedr, Amr and Castellani, Francesco},
	journal   = {Physics of Fluids},
	title     = {Large eddy simulation of the effect of blade rotation on laminar separation bubbles in horizontal axis wind turbines},
	year      = {2025},
	pages     = {044109},
	volume    = {37},
	comment   = {Perform LES of a wind turbine blade. Compared to a wing, the bubble appears shorter and flatter which reduces drag and lift, enhancing efficiency
	Very nice visualization of the Reynolds stresses compared to a wing. The typical peak in the Reynolds stress is not visible. Instead, a smeared out Reynolds stress is visible and the peak stress is much lower
	The Cp is also very very different between a 2D and 3D case with the 2D flow having a more distinct pressure plateau},
	doi       = {10.1063/5.0261925},
	publisher = {AIP Publishing},
}

@PhdThesis{Himmelskamp1945,
  author  = {Himmelskamp, H.},
  school  = {Göttingen},
  title   = {Profile investigations on a rotating airscrew},
  year    = {1945},
  comment = {The first work to describe that lift is much higher for propellers than airfoils because stall is delayed},
}

@Article{Ellsworth1991,
	author  = {Ellsworth, R. H. and Mueller, T. J.},
	journal = {Experiments in Fluids},
	title   = {Airfoil boundary layer measurements at low {R}e in an accelerating flow from a nonzero velocity},
	year    = {1991},
	number  = {6},
	pages   = {368--374},
	volume  = {11},
	comment = {Perform hotwire measurements over a wing between Re 100.000-150.000
	Use a variable frequency drive motor with different blockages to get different accelerations
	Free-stream is changed by 1-2 m/s (6m/s reference) over 150 ms
	The separation bubble shifts opposite in dynamic conditions than in static ones},
	doi     = {10.1007/BF00211791},
}

@InProceedings{Sekula2022,
  author    = {Sekula, Martin and Russell, Carl},
  booktitle = {Vertical Flight Society’s 78th Annual Forum \& Technology Display},
  title     = {Time-{F}requency {A}nalysis of {E}xperimental and {A}nalytical {H}ub {L}oads of a {R}otor {U}ndergoing a {R}otor {S}peed {C}hange},
  year      = {2022},
  comment   = {Perform RPM variations from 1500 to 2500 for 600mm diameter blades
They compare with numerical data of CAMRAD II. They need to include different wake models to well-capture the experimental data.
Analysis is done with the Stockwell transform.
Dynamics are accounted for with Peters-He model
Ramps are conducted in 1 second
RPM is measured at 1.3Hz, they estimate the dynamic RPM from the thrust spectrum
Vibrations are similar to what we observe},
  doi       = {10.4050/F-0078-2022-17526},
}

@Article{Toppings2025,
  author    = {Toppings, Connor E. and Yarusevych, Serhiy},
  journal   = {Journal of Fluid Mechanics},
  title     = {Transient dynamics of stall and reattachment at low {R}eynolds number},
  year      = {2025},
  pages     = {A38},
  volume    = {1011},
  doi       = {10.1017/jfm.2025.348},
  publisher = {Cambridge University Press (CUP)},
}

@Article{LeFouest2021,
  author    = {Le Fouest, Sébastien and Deparday, Julien and Mulleners, Karen},
  journal   = {Journal of Fluids and Structures},
  title     = {The dynamics and timescales of static stall},
  year      = {2021},
  issn      = {0889-9746},
  month     = jul,
  pages     = {103304},
  volume    = {104},
  comment   = {Perform pitching motions of an airfoil in water at Re 750.000
The reduced frequency is varied between 0.00013 and 1.3
They find a delay of 32 convective time units when stall sets in
For sharp step increases, this reaction time drops to 15 convective time units},
  doi       = {10.1016/j.jfluidstructs.2021.103304},
  publisher = {Elsevier BV},
}

@Article{Woodgate2021,
  author    = {Woodgate, Mark A. and Shi, Yongjie and Fitzgibbon, Thomas A. and Barakos, George N. and Li, Pan},
  journal   = {Aerospace Science and Technology},
  title     = {Simulation of step input in collective pitch for hovering rotor},
  year      = {2021},
  pages     = {106425},
  volume    = {110},
  comment   = {Not the best paper in the world, but it is similar to ours.
Steps of pitch are analyzed for a 1m diameter rotor with experiments and CFD. the pitch angle rate is 40 deg/s (experiments) and already shows overshoot. Rise-times seem similar to what we observe.
Their reduced order model does not capture the full dynamics during transients.
They validate their method with some Naca report from Carpenter1953},
  doi       = {10.1016/j.ast.2020.106425},
  publisher = {Elsevier BV},
}

@Article{Weiss2020,
	author    = {Weiss, Armin and Wolf, C. Christian and Kaufmann, Kurt and Braukmann, Johannes N. and Heineck, James T. and Raffel, Markus},
	journal   = {Experiments in Fluids},
	title     = {Unsteady boundary-layer transition measurements and computations on a rotating blade under cyclic pitch conditions},
	year      = {2020},
	number    = {2},
	pages     = {61},
	volume    = {61},
	comment   = {1.3m rotor with 1/rev swashplate actuation.
	Boundary layer transition is measured with differential infrared thermography.
	Rotation frequency is 5 times below our range
	Unsteady k is 0.074, slightly above the typical threshold.
	They observe significiant hysteresis in the transition point that increases with larger amplitudes and frrequencies.
	Mention a temperature lag hysteresis for DIT
	The transition varies across the span/cycle},
	doi       = {10.1007/s00348-020-2899-7},
	publisher = {Springer Science and Business Media LLC},
}

@TechReport{Carpenter1953,
  author      = {Paul J. Carpenter and Bernard Fridovich},
  institution = {Langley Aeronautical Laboratory},
  title       = {Effect of a rapid blade-pitch increase on the thrust and induced-velocity response of a full-scale helicopter rotor},
  year        = {1953},
  number      = {NACA TN-3044},
  comment     = {Perform pitch steps at varying height and speed.
Curves of  ct_max/ct_final over the pitch speed collapses for pitch steps from 0 to 3-12
Precursor is Carpenter1950, but they don't mention what load cell was used},
}

@TechReport{Carmichael1981,
	author      = {B. H. Carmichael},
	institution = {NASA CR-165803-VOL-1},
	title       = {Low {R}eynolds number airfoil survey},
	year        = {1981},
	comment     = {Nice fundamental paper showing that the BL typically transitions downstream of the separation},
}

@Article{Jaroslawski2022,
  author  = {Jaroslawski, Thomas and Forte, Maxime and Moschetta, Jean-Marc and Delattre, Gregory and Gowree, Erwin R.},
  journal = {Experimental Thermal and Fluid Science},
  title   = {Characterisation of boundary layer transition over a low {R}eynolds number rotor},
  year    = {2022},
  pages   = {110485},
  volume  = {130},
  comment = {Phase-locked IR thermography plus thrust/torque on a three-bladed untwisted NACA0012 rotor in hover (R = 0.125 m, c = 0.025 m, AR = 5, α = 10°, Re_tip = 6.2×10³--1.44×10⁵), smooth and with 2D/3D roughness trips at 0.05c and 0.28c. On the smooth blade the elevated-I_n region is identified as an LSB, and the extent of the laminar separation zone shrinks with increasing RPM --- the rotor equivalent of the 2D Re trend. Two rotor-specific observations matter here: (i) the LSB is strongly three-dimensional, with spanwise (radial) non-uniformity that becomes more pronounced with rotational speed, unlike the spanwise-uniform bubble on a 2D wing; (ii) radial tilting of roughness wakes indicates spanwise flow driven by rotational forces and radial pressure gradients. The relevant scaling is the Rossby number, which for a rotor in hover reduces to Ro = AR = r/c (Lentink \& Dickinson) and is therefore set by blade geometry rather than Ω. At AR ≈ 5 rotational and convective accelerations are the same order; Weiss et al. found no rotational effect on transition or chordwise laminar extent at local AR = 4.76, while Hernandez found a stabilizing effect only as Ro → 1. The authors conclude that sectional BEMT-type analysis may be insufficient for transition on low-Re rotors.},
  doi     = {10.1016/j.expthermflusci.2021.110485},
}

@Article{Astarita2009,
	author    = {Astarita, T.},
	journal   = {Experiments in Fluids},
	title     = {Adaptive space resolution for {PIV}},
	year      = {2009},
	number    = {6},
	pages     = {1115--1123},
	volume    = {46},
	doi       = {10.1007/s00348-009-0618-5},
	publisher = {Springer Science and Business Media LLC},
}

@Article{Astarita2007,
	author  = {Astarita, Tommaso},
	journal = {Experiments in Fluids},
	title   = {Analysis of weighting windows for image deformation methods in {PIV}},
	year    = {2007},
	number  = {6},
	pages   = {859--872},
	volume  = {43},
	doi     = {10.1007/s00348-007-0314-2},
}

@Book{Raffel2018,
	author    = {Raffel, M. and Willert, C. E. and Scarano, F. and Kähler, C. J. and Wereley, S. T. and Kompenhans, J.},
	publisher = {Springer International Publishing AG},
	title     = {Particle {I}mage {V}elocimetry: {A} {P}ractical {G}uide},
	year      = {2018},
	edition   = {Third},
	doi       = {10.1007/978-3-319-68852-7},
}

@Book{Dabiri2019,
  author    = {Dabiri, Dana and Pecora, Charles},
  publisher = {IOP Publishing},
  title     = {Particle {T}racking {V}elocimetry},
  year      = {2019},
  isbn      = {978-0-7503-2203-4},
  comment   = {Nice overview about what PTV is, also to find the matching between two subsequent frames; cited by Mercier2024},
  doi       = {10.1088/978-0-7503-2203-4},
}

@Article{Keane1995,
	author  = {R. D. Keane and R. J. Adrian and Y. Zhang},
	journal = {Measurement Science and Technology},
	title   = {Super-resolution particle imaging velocimetry},
	year    = {1995},
	number  = {6},
	pages   = {754--768},
	volume  = {6},
	doi     = {10.1088/0957-0233/6/6/013},
}

@Article{Kaehler2012b,
	author     = {Kähler, Christian J. and Scharnowski, Sven and Cierpka, Christian},
	journal    = {Experiments in Fluids},
	title      = {On the uncertainty of digital {PIV} and {PTV} near walls},
	year       = {2012},
	number     = {6},
	pages      = {1641--1656},
	volume     = {52},
	comment    = {Comparison of averaging multiple correlations, ensemble correlation and ensemble PTV. Overall, PIV is biased near the wall, whereas PTV is not. The paper does not go into details on whether the particles near the wall follow the flow field.},
	doi        = {10.1007/s00348-012-1307-3},
	readstatus = {read},
}

@Article{Kaehler2012a,
	author      = {Kähler, Christian J. and Scharnowski, Sven and Cierpka, Christian},
	journal     = {Experiments in Fluids},
	title       = {On the resolution limit of digital particle image velocimetry},
	year        = {2012},
	issn        = {0723-4864},
	number      = {6},
	pages       = {1629--1639},
	volume      = {52},
	affiliation = {Institute of Fluid Mechanics and Aerodynamics, Universität der Bundeswehr München, 85577 Neubiberg, Germany},
	comment     = {Says that the limit is given by the particle diameter. Also introduces the concept of EPTV},
	doi         = {10.1007/s00348-012-1280-x},
	readstatus  = {read},
}

@Article{Kaehler2016,
	author     = {Christian J. Kähler and Tommaso Astarita and Pavlos P. Vlachos and Jun Sakakibara and Rainer Hain and Stefano Discetti and Roderick R. {La Foy} and Christian Cierpka},
	journal    = {Experiments in Fluids},
	title      = {Main results of the 4th {I}nternational {PIV} {C}hallenge},
	year       = {2016},
	pages      = {97},
	volume     = {57},
	comment    = {PTV better than PIV},
	doi        = {10.1007/s00348-016-2173-1},
	readstatus = {skimmed},
}

@Article{Raiola2020,
  author  = {Raiola, Marco and Lopez-Nuñez, Elena and Cafiero, Gioacchino and Discetti, Stefano},
  journal = {Measurement Science and Technology},
  title   = {Adaptive ensemble {PTV}},
  year    = {2020},
  month   = {08},
  pages   = {085301},
  volume  = {31},
  comment = {Stretched interrogation regions for local turbulence statistics, reynoldsstress},
  doi     = {10.1088/1361-6501/ab82bf},
}

@Article{Agueera2016,
  author     = {Nereida Ag{\"u}era and Gioacchino Cafiero and Tommaso Astarita and Stefano Discetti},
  journal    = {Measurement Science and Technology},
  title      = {Ensemble {3D} {PTV} for high resolution turbulent statistics},
  year       = {2016},
  number     = {12},
  pages      = {124011},
  volume     = {27},
  comment    = {Use local polynomial fitting in the bins to obtain turbulent statistics.},
  doi        = {10.1088/0957-0233/27/12/124011},
  readstatus = {read},
}

@Article{Ratz2024,
	author  = {Manuel Ratz and Miguel Alfonso Mendez},
	journal = {Experiments in Fluids},
	title   = {A meshless and binless approach to compute statistics in {3D} ensemble {PTV}},
	year    = {2024},
	pages   = {142},
	volume  = {65},
	doi     = {10.1007/s00348-024-03878-x},
}

@Article{Rigutto2026,
	author  = {Rigutto, Damien and Ratz, Manuel and Mendez, Miguel A.},
	journal = {Experiments in Fluids},
	title   = {A meshless data-tailored approach to compute statistics from scattered data with adaptive radial basis functions},
	year    = {2026},
	pages   = {103},
	volume  = {67},
	doi     = {10.1007/s00348-026-04257-4},
}

@Article{Sperotto2024a,
	author  = {P. Sperotto and M. Ratz and M. A. Mendez},
	journal = {Journal of Open Source Software},
	title   = {{SPICY}: a {P}ython toolbox for meshless assimilation from image velocimetry using radial basis functions},
	year    = {2024},
	number  = {93},
	pages   = {5749},
	volume  = {9},
	doi     = {10.21105/joss.05749},
}

@Article{Ratz2026a,
  author  = {Manuel Ratz and Alessandro Parente and Miguel Alfonso Mendez},
  journal = {Computers \& Fluids},
  title   = {Meshless data-driven decompositions with {RBF}-based inner products},
  year    = {2026},
  pages   = {107133},
  volume  = {315},
  doi     = {10.1016/j.compfluid.2026.107133},
}

@Article{Lissaman1983,
  author  = {Lissaman, P. B. S.},
  journal = {Annual Review of Fluid Mechanics},
  title   = {Low-{R}eynolds-{N}umber {A}irfoils},
  year    = {1983},
  number  = {1},
  pages   = {223--239},
  volume  = {15},
  comment = {Very nice citation to give some references on laminar separation bubbles which only occur at low Reynolds number},
  doi     = {10.1146/annurev.fl.15.010183.001255},
}

@Article{Mueller2003,
  author  = {Mueller, Thomas J. and DeLaurier, James D.},
  journal = {Annual Review of Fluid Mechanics},
  title   = {Aerodynamics of {S}mall {V}ehicles},
  year    = {2003},
  pages   = {89--111},
  volume  = {35},
  comment = {Review mostly focused on wings at low Reynolds.
Above Re=50.000, the boundary layer can reattach.
Between Re=70.000-200.000, the flow is mostly laminar.
Very thorough overviw on wings, airfoils, and flapping applications.},
  doi     = {10.1146/annurev.fluid.35.101101.161102},
}

@Article{Yang2008,
  author  = {Yang, Zifeng and Hu, Hui},
  journal = {Journal of Aircraft},
  title   = {Laminar {F}low {S}eparation and {T}ransition on a {L}ow-{R}eynolds-{N}umber {A}irfoil},
  year    = {2008},
  number  = {3},
  pages   = {1067--1070},
  volume  = {45},
  comment = {Fundamental overview how LSB physics change with angle of attack},
  doi     = {10.2514/1.35051},
}

@Article{Wang2014,
  author  = {Wang, S. and Zhou, Y. and Alam, Md. Mahbub and Yang, H.},
  journal = {Physics of Fluids},
  title   = {Turbulent intensity and {R}eynolds number effects on an airfoil at low {R}eynolds numbers},
  year    = {2014},
  issn    = {1089-7666},
  pages   = {115107},
  volume  = {26},
  comment = {Perform measurements of an airfoil at different turbulence levels and Reynolds.
Identify the ultra-low, low, medium and high Reynolds regime (UAVs are low)
The stall characteristics change significantly among them.},
  doi     = {10.1063/1.4901969},
}

@Article{Winslow2018,
	author   = {Winslow, Justin and Otsuka, Hikaru and Govindarajan, Bharath and Chopra, Inderjit},
	journal  = {Journal of Aircraft},
	title    = {Basic {U}nderstanding of {A}irfoil {C}haracteristics at {L}ow {R}eynolds {N}umbers ($10^4$--$10^5$)},
	year     = {2018},
	number   = {3},
	pages    = {1050--1061},
	volume   = {55},
	comment  = {Study low Reynolds airfoils with URANS, spalart allmaras and an intermittency tracking model.
	They compare lift and drag with experimental measurements and reach a good agreement.
	They want to promote their solver and show that it can well predict the transition and LSB
	Very nice overview of what changes for low Reynolds airfoils.
	Laminar to turbulent transition and the like happens.
	They use an inhouse code TURNS2D to characterize the separation},
	doi      = {10.2514/1.C034415},
}

@Article{Yu2024b,
  author    = {Yu, Meilin and Hrynuk, John T. and Booth, David T. and Poudel, Naresh},
  journal   = {Aerospace Science and Technology},
  title     = {Freestream turbulence effects on low {R}eynolds number {NACA} 0012 airfoil laminar separation bubble and lift generation},
  year      = {2024},
  pages     = {109145},
  volume    = {149},
  doi       = {10.1016/j.ast.2024.109145},
  publisher = {Elsevier BV},
}

@Article{Toppings2023,
	author  = {Toppings, Connor and Yarusevych, Serhiy},
	journal = {Experiments in Fluids},
	title   = {Transient dynamics of laminar separation bubble formation and bursting},
	year    = {2023},
	pages   = {57},
	volume  = {64},
	comment = {Vary the Reynolds number on a NACA 0018, where at min/max Re, the flow is separated/reattached.
	Flow is measured with time-resolved/low frequency PIV, surface pressure with 67 pressure taps. 13 (2) repetitions with low speed (high speed) PIV.
	At low Re, the c_p stays flat after x/c=0.2, while a distinct plateau is present from x/c=0.2-0.5 for the higher Re. The c_p is also significantly reduced when stalled.
	During reattachment, the shear layer oscillates.
	The dynamics of LSB formation are governed primarily by the bifurcation between limiting flow states.},
	doi     = {10.1007/s00348-023-03590-2},
}

@Article{Hassanalian2017,
  author   = {M. Hassanalian and A. Abdelkefi},
  journal  = {Progress in Aerospace Sciences},
  title    = {Classifications, applications, and design challenges of drones: A review},
  year     = {2017},
  issn     = {0376-0421},
  pages    = {99--131},
  volume   = {91},
  doi      = {10.1016/j.paerosci.2017.04.003},
}

@Article{Ayamga2021,
  author   = {Matthew Ayamga and Selorm Akaba and Albert Apotele Nyaaba},
  journal  = {Technological Forecasting and Social Change},
  title    = {Multifaceted applicability of drones: A review},
  year     = {2021},
  issn     = {0040-1625},
  pages    = {120677},
  volume   = {167},
  doi      = {10.1016/j.techfore.2021.120677},
}

@InProceedings{Paolillo2024,
  author    = {Paolillo, Gerardo and Astarita, Tommaso},
  booktitle = {21st {I}nternational {S}ymposium on {A}pplications of {L}aser and {I}maging {T}echniques to {F}luid {M}echanics},
  title     = {{PaIRS-UniNa}: a robust and accurate free tool for digital particle image velocimetry and optical camera calibration},
  year      = {2024},
  doi       = {10.55037/lxlaser.21st.120},
}

@Article{Scarano2000,
	author  = {F. Scarano and M. L. Riethmuller},
	journal = {Experiments in Fluids},
	title   = {Advances in iterative multigrid {PIV} image processing},
	year    = {2000},
	pages   = {S051--S060},
	volume  = {29 (Suppl 1)},
	comment = {Original description of the window deformation technique.},
	doi     = {10.1007/s003480070007},
}

@Article{Westerweel2005,
	author  = {Westerweel, Jerry and Scarano, Fulvio},
	journal = {Experiments in Fluids},
	title   = {Universal outlier detection for {PIV} data},
	year    = {2005},
	number  = {6},
	pages   = {1096--1100},
	volume  = {39},
	doi     = {10.1007/s00348-005-0016-6},
}

@Article{Tirelli2025a,
	author  = {Tirelli, I. and Mendez, M. A. and Ianiro, A. and Discetti, S.},
	journal = {Proceedings of the Royal Society A: Mathematical, Physical and Engineering Sciences},
	title   = {A meshless method to compute the proper orthogonal decomposition and its variants from scattered data},
	year    = {2025},
	number  = {2313},
	pages   = {20240526},
	volume  = {481},
	comment = {Meshless POD paper from Iacopo, just for reference},
	doi     = {10.1098/rspa.2024.0526},
}

@Book{Gonzalez2017,
	author    = {Gonzalez, Rafael C. and Woods, Richard E.},
	publisher = {Pearson},
	title     = {Digital {I}mage {P}rocessing},
	year      = {2017},
	address   = {New York, NY},
	edition   = {Fourth},
	isbn      = {978-0-13-335672-4},
}

@Article{Heyman2019,
  author    = {Joris Heyman},
  journal   = {Computers \& Geosciences},
  title     = {Trac{T}rac: A fast multi-object tracking algorithm for motion estimation},
  year      = {2019},
  month     = {jul},
  pages     = {11--18},
  volume    = {128},
  comment   = {Use difference of Gaussians/Laplacians to perform background subtraction on a thresholded image
Subpixel accuracy comes from  fitting a Gaussian or Quadratic to the found intensities on the filtered image
It always needs the time-resolved data (?)},
  doi       = {10.1016/j.cageo.2019.03.007},
  publisher = {Elsevier {BV}},
}

@InCollection{Lumley1981,
  author    = {J. L. Lumley},
  booktitle = {Transition and Turbulence},
  publisher = {Academic Press},
  title     = {Coherent {S}tructures in {T}urbulence},
  year      = {1981},
  editor    = {R. E. Meyer},
  isbn      = {978-0-12-493240-1},
  pages     = {215--242},
  comment   = {Seminal paper by Lumley on POD application},
  doi       = {10.1016/B978-0-12-493240-1.50017-X},
}

@Article{Berkooz1993,
  author  = {Berkooz, G. and Holmes, P. and Lumley, J. L.},
  journal = {Annual Review of Fluid Mechanics},
  title   = {The {P}roper {O}rthogonal {D}ecomposition in the {A}nalysis of {T}urbulent {F}lows},
  year    = {1993},
  issn    = {1545-4479},
  pages   = {539--575},
  volume  = {25},
  comment = {Historical review paper of the POD which introduces it as an integral instead of the usual matrix factorization},
  doi     = {10.1146/annurev.fl.25.010193.002543},
}

@Article{Toppings2021,
  author  = {Toppings, Connor E. and Yarusevych, Serhiy},
  journal = {Journal of Fluid Mechanics},
  title   = {Structure and dynamics of a laminar separation bubble near a wingtip},
  year    = {2021},
  pages   = {A39},
  volume  = {929},
  doi     = {10.1017/jfm.2021.881},
}

@Article{Mulleners2012b,
  author  = {Mulleners, K. and Kindler, K. and Raffel, M.},
  journal = {Aerospace Science and Technology},
  title   = {Dynamic stall on a fully equipped helicopter model},
  year    = {2012},
  number  = {1},
  pages   = {72--76},
  volume  = {19},
  comment = {Perform phase-locked PIV measurements on a rotating helicopter blade.
Intro clearly states that 3D measurements are important because a 2D polar does not tell the full story.},
  doi     = {10.1016/j.ast.2011.03.013},
}

@Article{Schwermer2019,
  author    = {Schwermer, Till and Gardner, Anthony D. and Raffel, Markus},
  journal   = {Journal of the American Helicopter Society},
  title     = {A {N}ovel {E}xperiment to {U}nderstand the {D}ynamic {S}tall {P}henomenon in {R}otor {A}xial {F}light},
  year      = {2019},
  issn      = {2161-6027},
  month     = jan,
  number    = {1},
  pages     = {1--11},
  volume    = {64},
  comment   = {Describe a facility to measure unsteady pitching to analyze dynamic stall of rotors.},
  doi       = {10.4050/jahs.64.012004},
  publisher = {American Helicopter Society},
}

@Book{Leishman2016,
	author    = {J. Gordon Leishman},
	publisher = {Cambridge University Press},
	title     = {Principles of {H}elicopter {A}erodynamics},
	year      = {2006},
	edition   = {Second},
	isbn      = {9781107013353},
}

@Article{Zhang2000,
	author  = {Zhang, X. and Song, K. Z. and Lu, M. W. and Liu, X.},
	journal = {Computational Mechanics},
	title   = {Meshless methods based on collocation with radial basis functions},
	year    = {2000},
	number  = {4},
	pages   = {333--343},
	volume  = {26},
	comment = {Describe RBFs as TRULY meshless methods compared to things like Galerkin and the likes.
	Compare different Compactly supported RBFs},
	doi     = {10.1007/s004660000181},
}

@Article{Fornberg2015,
	author    = {Fornberg, Bengt and Flyer, Natasha},
	journal   = {Acta Numerica},
	title     = {Solving {PDE}s with radial basis functions},
	year      = {2015},
	pages     = {215--258},
	volume    = {24},
	comment   = {Good overview over the basics of RBFs},
	doi       = {10.1017/S0962492914000130},
	publisher = {Cambridge University Press},
}

@Article{Yarusevych2006,
  author    = {Yarusevych, Serhiy and Sullivan, Pierre E. and Kawall, John G.},
  journal   = {Physics of Fluids},
  title     = {Coherent structures in an airfoil boundary layer and wake at low {R}eynolds numbers},
  year      = {2006},
  issn      = {1089-7666},
  pages     = {044101},
  volume    = {18},
  comment   = {Perform measurements at Re=50.000-150.000 at AoA5.
For low Reynolds, the shear layer separates. At higher Reynolds, the LSB reattaches which leads to smaller coherent structures in the wake.
At high AoA, inviscid theory leads to poor predicition of the suction peak.
The incoherence in the wake is computed based on the cross correlation in time.
The vortex shedding frequency nicely shows the difference between attaached and separated bubble flow.},
  doi       = {10.1063/1.2187069},
  publisher = {AIP Publishing},
}

@Article{Bastedo1986,
  author    = {Bastedo, William G. and Mueller, Thomas J.},
  journal   = {Journal of Aircraft},
  title     = {Spanwise variation of laminar separation bubbles on wings at low {R}eynolds number},
  year      = {1986},
  issn      = {1533-3868},
  number    = {9},
  pages     = {687--694},
  volume    = {23},
  comment   = {Mention hysteresis occuring when we move past stall.
Re between 80.000 and 200.000. For low Re, the LSB bursts for AoA < 6 and reattaches above.},
  doi       = {10.2514/3.45363},
  publisher = {American Institute of Aeronautics and Astronautics (AIAA)},
}

@Article{Toppings2025c,
  author    = {Toppings, Connor E. and Yarusevych, Serhiy},
  journal   = {AIAA Journal},
  title     = {Spontaneous {L}aminar {S}eparation {B}ubble {B}ursting on an {A}irfoil},
  year      = {2025},
  number    = {3},
  pages     = {983--992},
  volume    = {63},
  comment   = {Show that between reattached/separated boundary layer states.
The LSB can reattach for some snapshots, these are found through conditional averaging},
  doi       = {10.2514/1.j064510},
  publisher = {American Institute of Aeronautics and Astronautics (AIAA)},
}

@Article{Zaman1989,
	author    = {Zaman, K. B. M. Q. and {McKinzie}, D. J. and Rumsey, C. L.},
	journal   = {Journal of Fluid Mechanics},
	title     = {A natural low-frequency oscillation of the flow over an airfoil near stalling conditions},
	year      = {1989},
	issn      = {1469-7645},
	month     = May,
	pages     = {403--442},
	volume    = {202},
	doi       = {10.1017/s0022112089001230},
	publisher = {Cambridge University Press (CUP)},
}

@Article{Broeren2001,
  author  = {Broeren, Andy P. and Bragg, Michael B.},
  journal = {AIAA Journal},
  title   = {Spanwise {V}ariation in the {U}nsteady {S}talling {F}lowfields of {T}wo-{D}imensional {A}irfoil {M}odels},
  year    = {2001},
  number  = {9},
  pages   = {1641--1651},
  volume  = {39},
  comment = {Characterize intermittent stall, but at Reynolds 300.000.},
  doi     = {10.2514/2.1501},
}

@Article{Almutairi2010,
  author    = {Almutairi, Jaber H. and Jones, Lloyd E. and Sandham, Neil D.},
  journal   = {AIAA Journal},
  title     = {Intermittent Bursting of a Laminar Separation Bubble on an Airfoil},
  year      = {2010},
  issn      = {1533-385X},
  month     = Feb,
  number    = {2},
  pages     = {414--426},
  volume    = {48},
  comment   = {Characterize intermittent bursting of an LSB near stall with LES.},
  doi       = {10.2514/1.44298},
  publisher = {American Institute of Aeronautics and Astronautics (AIAA)},
}

@Article{Yarusevych2009,
  author    = {Yarusevych, S. and Sullivan, P. E. and Kawall, J. G.},
  journal   = {Journal of Fluid Mechanics},
  title     = {On vortex shedding from an airfoil in low-{R}eynolds-number flows},
  year      = {2009},
  pages     = {245--271},
  volume    = {632},
  doi       = {10.1017/s0022112009007058},
  publisher = {Cambridge University Press (CUP)},
}

@Article{Escoufier1973,
	author  = {Escoufier, Yves},
	journal = {Biometrics},
	title   = {Le {T}raitement des {V}ariables {V}ectorielles},
	year    = {1973},
	number  = {4},
	pages   = {751--760},
	volume  = {29},
	doi     = {10.2307/2529140},
}

@Article{Robert1976,
	author    = {Robert, P. and Escoufier, Y.},
	journal   = {Applied Statistics},
	title     = {A {U}nifying {T}ool for {L}inear {M}ultivariate {S}tatistical {M}ethods: The {RV}-{C}oefficient},
	year      = {1976},
	issn      = {0035-9254},
	number    = {3},
	pages     = {257--265},
	volume    = {25},
	doi       = {10.2307/2347233},
	publisher = {JSTOR},
}

@Article{Himeno2014,
	author    = {Himeno, Tetsuto and Yamada, Takayuki},
	journal   = {Journal of Multivariate Analysis},
	title     = {Estimations for some functions of covariance matrix in high dimension under non-normality and its applications},
	year      = {2014},
	issn      = {0047-259X},
	pages     = {27--44},
	volume    = {130},
	doi       = {10.1016/j.jmva.2014.04.020},
	publisher = {Elsevier BV},
}

@Article{Burgmann2008,
	author  = {S. Burgmann and W. Schröder},
	journal = {Experiments in Fluids},
	title   = {Investigation of the vortex induced unsteadiness of a separation bubble via time-resolved and scanning {PIV} measurements},
	year    = {2008},
	number  = {4},
	pages   = {675--691},
	volume  = {45},
	doi     = {10.1007/s00348-008-0548-7},
}

@Article{Boutilier2012,
	author   = {Boutilier, Michael S. H. and Yarusevych, Serhiy},
	journal  = {Experiments in Fluids},
	title    = {Parametric study of separation and transition characteristics over an airfoil at low {R}eynolds numbers},
	year     = {2012},
	number   = {6},
	pages    = {1491--1506},
	volume   = {52},
	comment  = {Perform Timeresolve surface pressure measurements for Reynolds between 50k and 250k at AoA between 0 and 21
	They show that the lift does not increase beyond 6 degree AoA because the LSB forms near the leading edge and flattens the lift curve. Above stall, the shear layer does not reattach and significantly reduces lift.
	With decreasing angle of attack, the LSB gets larger and moves toward the trailing edge},
	doi      = {10.1007/s00348-012-1270-z},
}

@Article{Fava2024b,
	author    = {Fava, T. C. L. and Massaro, D. and Schlatter, P. and Henningson, D. S. and Hanifi, A.},
	journal   = {Journal of Fluid Mechanics},
	title     = {Transition to turbulence on a rotating wind turbine blade at {$Re_c=3 \times 10^5$}},
	year      = {2024},
	pages    = {A54},
	volume    = {999},
	comment   = {Same geometry, Ro_c swept 0.052-0.314. At matched AoA = 4.2 deg the bubble is 3.6x thinner than at 1e5 (h_max/c = 7.6e-3) and closes at x = 0.52 instead of running to the trailing edge, while x_tr shifts only 0.50 to 0.467 --- Re controls closure, not onset. h_max/delta\* rises to 0.82, so the bubble does not scale with the BL. Thin bubbles (h_max/delta\* = 0.27) switch from KH roll-up to a wall-influenced TS/KH blend with subharmonic lambda vortices. Rotation effect nearly vanishes at this Re (4% thickness change). Hover maps to Ro_r = 1, Ro_c = c/r, i.e. cases 4C/4D, where crossflow reaches 28-56% U_inf and moves transition to the LE. Open: nothing below 1e5, no imposed transients, spanwise-periodic slice, no load/C_T link.},
	doi       = {10.1017/jfm.2024.913},
	publisher = {Cambridge University Press (CUP)},
}

@Article{Peters1995,
	author    = {Peters, David A. and He, Cheng Jian},
	journal   = {Journal of Aircraft},
	title     = {Finite state induced flow models. {II} - {T}hree-dimensional rotor disk},
	year      = {1995},
	number    = {2},
	pages     = {323--333},
	volume    = {32},
	comment   = {Build an inflow model based on potential theory.},
	doi       = {10.2514/3.46719},
}

@Article{Pitt1981,
	author  = {Pitt, D. M. and Peters, D. A.},
	journal = {Vertica},
	title   = {Theoretical {P}rediction of {D}ynamic-{I}nflow {D}erivatives},
	year    = {1981},
	number  = {1},
	pages   = {21--34},
	volume  = {5},
}

@Article{Peters1991,
	author    = {Peters, David A. and He, Cheng Jian},
	journal   = {Journal of the American Helicopter Society},
	title     = {Correlation of {M}easured {I}nduced {V}elocities with a {F}inite-{S}tate {W}ake {M}odel},
	year      = {1991},
	number    = {3},
	pages     = {59--70},
	volume    = {36},
	doi       = {10.4050/jahs.36.59},
	publisher = {American Helicopter Society},
}

@Article{Dwork2021,
	author    = {Dwork, Nicholas and Baron, Corey A. and Johnson, Ethan M. I. and O’Connor, Daniel and Pauly, John M. and Larson, Peder E. Z.},
	journal   = {Magnetic Resonance Imaging},
	title     = {Fast variable density {P}oisson-disc sample generation with directional variation for compressed sensing in {MRI}},
	year      = {2021},
	pages     = {186--193},
	volume    = {77},
	doi       = {10.1016/j.mri.2020.11.012},
	publisher = {Elsevier BV},
}

@InProceedings{Duraisamy2008,
	author    = {Karthikeyan Duraisamy and Richard Brown},
	booktitle = {64th American Helicopter Society Annual Forum},
	title     = {Aerodynamic response of a hovering rotor to ramp change in pitch input},
	year      = {2008},
	comment   = {Compare (i) dynamic inflow, (ii) Lifting line vorticity transport, and (iii) 3D URANS for pitch ramps
	1. If the rates are small, all do a good job.
	2. If the flow is attached, URANS and lifting line are equal.
	3. If separation occurs, lifting line is insufficient.
	
	Use the carpenter accelerations, but a different rotor (unclear if they also used the velocities},
}

@Article{Tirelli2023b,
	author     = {Iacopo Tirelli and Andrea Ianiro and Stefano Discetti},
	journal    = {Experimental Thermal and Fluid Science},
	title      = {A simple trick to improve the accuracy of {PIV/PTV} data},
	year       = {2023},
	issn       = {0894-1777},
	pages      = {110872},
	volume     = {145},
	comment    = {Better computation to first obtain the mean and subtract it in every point.},
	doi        = {10.1016/j.expthermflusci.2023.110872},
	readstatus = {read},
}

@Article{Greenblatt2023,
  author  = {Greenblatt, David and M{\"u}ller-Vahl, Hanns and Strangfeld, Christoph},
  title   = {Laminar separation bubble bursting in a surging stream},
  journal = {Physical Review Fluids},
  year    = {2023},
  volume  = {8},
  number  = {1},
  pages   = {L012102},
  doi     = {10.1103/PhysRevFluids.8.L012102},
}

@Article{Strangfeld2025,
	author  = {Strangfeld, C. and Müller-Vahl, H. F. and Nayeri, C. N. and Paschereit, C. O. and Greenblatt, D.},
	journal = {Journal of Fluid Mechanics},
	title   = {Airfoil synchronous surging and pitching},
	year    = {2025},
	pages   = {A41},
	volume  = {1009},
	comment = {Perform experiments/simulations in prestall conditions.
	Differences to theory are associated to an LSB as tripping gave agreements (this is mostly in older papers).
	Synchronous pitching/surging with varying phase difference. If both are in phase, theory holds; if not, it doens't.
	Surge induced pressure gradient dominates the pitching one.},
	doi     = {10.1017/jfm.2025.220},
}

@Article{Jardin2026,
	author  = {Jardin, T. and Ferrand, V. and Gowree, E. R.},
	journal = {International Journal of Heat and Fluid Flow},
	title   = {{NACA0012} airfoil at {R}eynolds numbers between 50,000 and 140,000 {—} {P}art 2: {O}scillating streamwise flow},
	year    = {2026},
	pages   = {110425},
	volume  = {120},
	comment = {Wind tunnel experiments and simulations at 0, 2.5 and 5 AoA.
	Acceleration delays separation, and deceleration promotes it. Lift is smaller (higher) during acceleration (deceleration).
	Unsteady theory fails when the flow switches between separated/reattachment.
	Non-dimensional frequencies are relatively high at 0.0625 (one OOM above).
	If we switch between separation/reattachment, there is no clear hysteresis. Instead, a figure-8 loop is observed.},
	doi     = {10.1016/j.ijheatfluidflow.2026.110425},
}

@Misc{Ratz2026g,
	author       = {Ratz, Manuel and Sciacchitano, Andrea and Mendez, Miguel Alfonso},
	howpublished = {Zenodo},
	note         = {Version 1.0.0 [dataset]},
	title        = {Dataset of: "{O}n the vortex shedding from a propeller at low {R}eynolds numbers in transient conditions"},
	year         = {2026},
	doi          = {10.5281/zenodo.25200618},
	copyright = {Creative Commons Attribution 4.0 International},
	language  = {en},
}

\end{document}